\pdfoutput=1
\documentclass[aps,prd,amsmath,floats,floatfix, twocolumn,
superscriptaddress,nofootinbib,showpacs,longbibliography]{revtex4-1}
\usepackage[T1]{fontenc}
\usepackage[utf8]{inputenc}
\usepackage{lmodern}

\usepackage{verbatim}
\usepackage{makecell}

\usepackage[dvipsnames, usenames]{xcolor}
\definecolor{linkcolor}{rgb}{0.0,0.3,0.5}
\usepackage[hypertexnames=false, unicode, colorlinks=true, linkcolor=linkcolor,
citecolor=linkcolor, filecolor=linkcolor,urlcolor=linkcolor,
pdfusetitle]{hyperref}

\usepackage[all]{hypcap}
\usepackage{graphicx}
\usepackage{xspace}
\usepackage{braket}
\usepackage{amssymb}
\usepackage[normalem]{ulem} %
\usepackage{bm} %
\usepackage{empheq} %

\usepackage{array}
\usepackage{multirow}
\usepackage{microtype}

\usepackage{lipsum}  

\usepackage{blindtext}
\usepackage{mathrsfs}
\usepackage{orcidlink}
\usepackage{comment}
\graphicspath{%
  {figs/}%
}

\DeclareMathAlphabet{\mathpzc}{OT1}{pzc}{m}{it}

\newcommand{\UMassDMath}{\affiliation{Department of Mathematics, University of Massachusetts, Dartmouth, MA 02747, USA}}
\newcommand{\UMassDPhysics}{\affiliation{Department of Physics, University of Massachusetts, Dartmouth, MA 02747, USA}}
\newcommand{\CSCDRUMass}{\affiliation{Center for Scientific Computing and Data Science Research, University of Massachusetts, Dartmouth, MA 02747, USA}}
\newcommand{\URI}{\affiliation{Department of Physics and Center for Computational Research, University of Rhode Island, Kingston, RI 02881.}}

\newcommand{\TITLE}{\texorpdfstring{Superconvergent discontinuous Galerkin solver for the $s=\pm2$ Bardeen--Press equation with eccentric point-particle sources}{Superconvergent discontinuous Galerkin solver for the s=±2 Bardeen--Press equation with eccentric point-particle sources}}
\begin{document}
\title{\TITLE}

\author{Som Dev Bishoyi\,\orcidlink{0000-0002-2030-0639}} \email{sbishoyi@umassd.edu} \UMassDMath \CSCDRUMass
\author{Scott E. Field\,\orcidlink{0000-0002-6037-3277}} \UMassDMath \CSCDRUMass
\author{Gaurav Khanna} \URI \UMassDPhysics \CSCDRUMass
\author{Sigal Gottlieb\,\orcidlink{0000-0002-6526-3886}} \UMassDMath \CSCDRUMass
\author{Manas Vishal\,\orcidlink{0000-0003-3424-3505}}  \UMassDMath \CSCDRUMass

\date{\today}
\begin{abstract}
Accurate gravitational waveforms from extreme-mass-ratio inspirals are needed
to interpret signals from future space-based gravitational wave detectors.
We develop a time-domain discontinuous Galerkin (DG) solver
for the Bardeen--Press equation (the $a=0$ Teukolsky equation) to model gravitational waves from a
small black hole on an eccentric orbit around a much more massive Schwarzschild black hole.
Modeling the secondary as a point particle introduces first and second
derivatives of the Dirac delta distribution.
Distributional field redefinitions reduce the source to a Dirac delta
distribution, which we incorporate through a modified numerical flux.
We formulate the problem in Boyer--Lindquist
coordinates and evolve it on a particle-adapted moving grid.
This treatment yields global spectral accuracy even at the source's location.
To obtain stable evolutions, we impose inner and outer radiation boundary
conditions that suppress the spurious growth associated with inaccurate
boundary treatments in earlier Boyer--Lindquist solvers.
We then use asymptotic waveform evaluation kernels to recover the signals
at null infinity and the horizon from a finite computational domain.
We test circular and eccentric orbits and multiple
harmonic modes, obtaining energy fluxes that agree with
independent frequency-domain results to better than $10^{-10}$ in relative error.
We also observe superconvergence in quantities measured at future null infinity.
These results suggest that the method could support gravitational self-force
calculations and efficient generation of accurate numerical waveforms for
extreme-mass-ratio inspirals.
\end{abstract}

\maketitle
\section{Introduction}
\label{Sec:Introduction}
Black hole perturbation theory provides a framework for studying
a variety of phenomena including gravitational
waves, quasinormal modes, late-time tails, and self-force effects.
One particularly important application is modeling extreme mass ratio inspirals
(EMRIs), a key source of gravitational waves for the Laser Interferometer
Space Antenna (LISA)~\cite{LISAConsortiumWaveformWorkingGroup:2023arg}.
These systems consist of a stellar-mass compact object (such as a black hole
or neutron star) orbiting a supermassive black hole~\cite{Amaro-Seoane_2007}.
The gravitational waves emitted by EMRIs carry detailed information about the
spacetime geometry around the supermassive black hole, making them valuable probes of
strong-field gravity and tests of general relativity.  
A significant proportion of EMRIs are expected to have eccentric
orbits~\cite{Amaro-Seoane_2007}, which produce more complex gravitational
waveforms. Accurately modeling these signals across a range of orbital
eccentricities is essential to realizing their scientific potential.

Waveform modeling for EMRIs is challenging because of the requirement
of sub-radian phase accuracy~\cite{CutlerFlanagan1994} over
$10^4 - 10^5$ orbital cycles~\cite{Khalvati:2025ric,Burke:2023lno,Nasipak:2023kej,LISAConsortiumWaveformWorkingGroup:2023arg}. In the standard problem
setup, the small mass ratio allows the smaller
object to be treated as a point particle sourcing a perturbation of the
background Kerr spacetime. At perturbative order, the
curvature perturbations obey the Teukolsky
equations~\cite{Teukolsky:1973ApJ}, with sources containing a Dirac delta
distribution and its derivatives.

Numerous approaches have been developed to solve the Teukolsky
equation in the time and frequency domains. When the sources have an approximately
discrete frequency spectrum such as in the case of quasi-circular or mildly eccentric orbits,
frequency domain solvers~\cite{fujita2005new} deliver high accuracy with speed due to the separability of
the Teukolsky equation in the frequency domain. However, for highly eccentric orbits,
the source term has a broad frequency spectrum and time-domain solvers are more
efficient~\cite{Barton:2008fd}. Close to regimes such as the plunge and merger, the frequency spectrum contains a
large number of harmonics and time-domain solvers become advantageous.

Among time-domain approaches, finite difference (FD) methods have
been used to evolve black hole perturbations~\cite{krivan1996dynamics,krivan1997dynamics}
and to compute radiation from particles in circular and eccentric
orbits~\cite{lopez2003perturbative,khanna2004teukolsky,burko2007accurate,sundararajan2007towards,zenginouglu2011null,sundararajan2008towards},
as well as during plunge and merger~\cite{sundararajan2010binary,burko2016gravitational}.
In addition to FD
schemes, pseudospectral
discretizations~\cite{harms2014new}, weighted essentially non-oscillatory
(WENO) methods~\cite{field2023gpu}, and finite-element methods~\cite{sopuerta2006finite}
have also been used.

A central numerical difficulty in particle-driven evolutions is the
distributional source. Representative treatments replace the Dirac delta
with a narrow Gaussian or a discrete representation supported on several
grid points~\cite{sundararajan2007towards,sundararajan2008towards,harms2014new}.
These approximations introduce errors associated with the representation of
the source~\cite{engquist2005discretization,tornberg2004numerical}. In
particular, a narrow smooth profile introduces a small length scale that
must be resolved spatially and can require smaller timesteps.
Accurate solutions are also needed both in the far field, where
waveforms and radiated energy fluxes are measured, and near the particle,
where local field information provides input to regularization procedures
for self-force calculations. Maintaining spectral accuracy at the source's
location is therefore useful beyond the computation of outgoing
radiation~\cite{Vishal:2023fye}. Multidomain methods
offer a way to treat the distribution directly. In this approach,
the distributional source is placed at
a subdomain interface, and its forcing is incorporated through interface
conditions or a modified numerical flux, while the solution remains smooth
within each source-free 
subdomain~\cite{canizares2010pseudospectral,field2009discontinuous,field2022discontinuous,Vishal:2023fye}.

The discontinuous Galerkin (DG) method provides a natural framework
for this interface treatment as it allows discontinuities between subdomains
and exactly incorporates the distributional source
through a modified numerical flux. Using particle-adapted
coordinates, this approach was developed for the Regge--Wheeler--Zerilli
gravitational perturbation equations with generic (including eccentric)
timelike geodesic sources~\cite{field2009discontinuous}; its treatment
of distributional sources was later extended 
and applied to the scalar Teukolsky equation,
which features a Dirac delta source without derivatives~\cite{Vishal:2023fye,Vishal:2025}.
The scalar solver uses hyperboloidal layers to access future null
infinity.

In this paper, we consider the Bardeen--Press equation, the
Schwarzschild specialization of the Teukolsky equation, sourced by a
non-spinning point particle in eccentric orbit.
This setting allows us to develop the treatment of the
singular gravitational source and its radial motion without the harmonic
mode coupling present on Kerr.
Compared to previous work~\cite{field2009discontinuous,Vishal:2023fye},
the main technical challenge is that the
gravitational source contains first and second radial derivatives
of the Dirac delta, which must be treated in coordinates that follow the
particle for eccentric orbits. We evolve the Bardeen--Press equation
directly, treating this source through two successive field redefinitions.
The resulting solver achieves global spectral accuracy, including at
the particle's location. We retain Boyer--Lindquist time slicing,
use a particle-adapted spatial map to keep the source at a fixed subdomain
interface, and couple the evolution to the radiation boundary and
teleportation kernels of Ref.~\cite{Bishoyi:2026dwl}.

Vaswani et al.~\cite{Vaswani:2026} demonstrated stable evolution of
the particle-sourced $s=-2$ Teukolsky equation using comoving hyperboloidal
coordinates. With Boyer--Lindquist time slicing, we show that the outer
radiation boundary condition suppresses the unphysical late-time growth
encountered in earlier $s=-2$ evolutions~\cite{Long:2021ufh}.
For spin-weight $s=+2$, an exponentially growing nonphysical solution can develop near the
horizon~\cite{Long:2021ufh,Burko:2016uvr}. We obtain stable direct evolution
with Boyer--Lindquist time slicing by truncating the horizon-side domain
and imposing an inner radiation boundary condition. Horizon teleportation
then recovers the absorbed flux without extending the numerical grid
into the problematic region.

The paper is organized as follows. Section~\ref{Sec:Evolution} presents
the source, first-order evolution system, boundary conditions, and waveform
and flux extraction. Section~\ref{Sec:NumericalScheme} describes the DG
method. Section~\ref{Sec:Experiments} presents results for circular and eccentric orbits.
Finally, Sec.~\ref{Sec:Summary} concludes with a discussion of future work.
Appendices~\ref{App:EccentricOrbits} and~\ref{sec:DiracRules} collect
geodesic equations and distributional identities. 
Appendix~\ref{App:HorizonKernels} discusses the horizon-side radiation boundary and teleportation kernels for $s=2$.

Throughout this manuscript, we employ geometrized units unless otherwise specified, where $G = c = 1$. 
\section{Evolution equations}
\label{Sec:Evolution}

\subsection{Teukolsky equation as a coupled 1+1D system}
\label{Sec:TeukEq1p1d}

The Teukolsky master equation describes scalar, vector, and tensor field perturbations in the space-time of
Kerr black holes~\cite{Teukolsky:1973ApJ}. In Boyer-Lindquist coordinates, this equation takes the form
\begin{eqnarray}
\label{eq:teuk0}
&&
-\left[\frac{(r^2 + a^2)^2 }{\Delta}-a^2\sin^2\theta\right]
         \partial_{tt}\Psi
-\frac{4 M a r}{\Delta}
         \partial_{t\phi}\Psi \nonumber \\
&&- 2s\left[r-\frac{M(r^2-a^2)}{\Delta}+ia\cos\theta\right]
         \partial_t\Psi\nonumber\\  
&&
+\,\Delta^{-s}\partial_r\left(\Delta^{s+1}\partial_r\Psi\right)
+\frac{1}{\sin\theta}\partial_\theta
\left(\sin\theta\partial_\theta\Psi\right)+\nonumber\\
&& \left[\frac{1}{\sin^2\theta}-\frac{a^2}{\Delta}\right] 
\partial_{\phi\phi}\Psi +\, 2s \left[\frac{a (r-M)}{\Delta} 
+ \frac{i \cos\theta}{\sin^2\theta}\right] \partial_\phi\Psi  \nonumber\\
&&- \left(s^2 \cot^2\theta - s \right) \Psi = -4 \pi \left(r^2 + a^2 \cos^2\theta \right) T  ,
\end{eqnarray}
where $s$ is the spin weight of $\Psi$, $T$ is a source term,
and $\Delta = r^2-2Mr+a^2$
in terms of the black hole mass $M$ and angular momentum per unit mass $a$.
Setting $a=0$, the Teukolsky equation reduces to the Bardeen-Press
equation~\cite{Bardeen:1973xb} governing curvature perturbations of the
Schwarzschild geometry. The master field $\Psi$ is proportional to the Weyl scalars $\Psi_0$ for
$s=+2$ and $\Psi_4$ for $s=-2$.

We follow Refs.~\cite{SteinThesis,dolan2013superradiant,barack2017time}
and derive
a 1+1D system of equations obeyed 
by the Teukolsky master functions. We first expand the solution
\begin{align}
\label{eq:anstaz}
\Psi(t,r,\theta,\phi) = \frac{1}{r \Delta^s} \sum_{\ell=|s|}^{\infty} \sum_{m=-\ell}^{\ell} \psi_{\ell m}(t,r) {}_sY_{\ell m}(\theta, \phi) \,,
\end{align}
in terms of the spin-weighted spherical harmonics 
${}_sY_{\ell m}(\theta, \phi)$ while simultaneously factoring out the
large-$r$ behavior of $\Psi$.

We follow the same definition and conventions as Ref.~\cite{Thorne:1980ru} and,
in particular, the harmonics are orthonormal when integrated over the sphere. 
Substituting Eq.~\eqref{eq:anstaz} into Eq.~\eqref{eq:teuk0} and using well-known properties of spherical spin-weighted harmonics (notably Eq.~25 from Ref.~\cite{barack2017time}),
the $a=0$ Teukolsky equation reduces to a set of decoupled 1+1 wave equations 
for the harmonic mode coefficients $\psi_{\ell m}(t,r)$. 

These equations take
on a particularly 
simple form after carrying out a coordinate transformation, $r \rightarrow x$, where
the tortoise coordinate $x = r + 2M \ln(r/2M-1)$ \footnote{The symbol $r_*$ is often used to denote
the tortoise coordinate, e.g. in Ref.~\cite{Vishal:2023fye} which our work builds upon. Here we instead follow the ``x'' notation of~\cite{field2009discontinuous} as it improves readability.}
is defined by $dx = (r^2/\Delta) dr$.
Expressed in $(t,x)$ coordinates, the equation obeyed by $\psi_{\ell m}$ is
\begin{align}
\label{eq:teuk0-1p1-v3}
& - \partial_{tt} \psi_{\ell m} + \partial_{x}\partial_{x} \psi_{\ell m} 
- \frac{2s(r-3M)}{r^2} \partial_{t} \psi_{\ell m} \nonumber \\
&-\frac{2s(r-M)}{r^2}\partial_{x}{\psi}_{\ell m} + V (r)\psi_{\ell m} 
= g_{\ell m}(t,x) \,,
\end{align}
where 
\begin{align} \label{eq:glm}
g_{\ell m}(t,x) =  -\frac{4 \pi  \Delta^{1+s}}{r} \int {}_s\overline{Y}_{\ell m} T d\Omega \,,
\end{align}
is the source term, and 
\begin{align}
V(r&)=  -\left(1-\frac{2M}{r}\right) \left[\frac{2M(s+1)}{r^{3}}+ \frac{(\ell - s)(\ell+s+1)}{r^2}\right] \label{eq:potential} \,,
\end{align}
is the potential.

Eq.~\eqref{eq:teuk0-1p1-v3} is the one we numerically solve after
carrying out a reduction to fully first-order form (see Sec.~\ref{Sec:First-Order}),
performing a change of dependent variables (see Secs.~\ref{Sec:RemoveSecondDirac} and~\ref{RemoveFirstDirac})
to remove the first and second derivatives of the Dirac delta,
and transforming it to comoving coordinates (see Sec.~\ref{Sec:Coordtrans}). 

\subsection{Coordinate transformation adapted to particle history}
\label{Sec:Coordtrans}

To solve Eq.~\eqref{eq:teuk0-1p1-v3} with the DG method, we first
introduce the particle-adapted coordinates of Ref.~\cite{field2009discontinuous}.
The transformation maps the computational domain,
$x \in [a,b]$, to a fixed interval
$[\xi_L,\xi_R]$ and keeps the particle at a fixed spatial coordinate $\xi_p$,
which we require to coincide with a subdomain interface throughout an eccentric orbit.
After the field redefinitions described below remove the derivatives of the
Dirac delta, the remaining distribution is incorporated through a modified
numerical flux, as detailed in Sec.~\ref{Sec:NumericalScheme}. The evolved fields
are smooth within each source-free subdomain, allowing spectral convergence
of their polynomial approximations.

We set $\xi_L=a$ and $\xi_R=b$, with the transformation chosen to
leave both boundary locations fixed, such that $x(\lambda,\xi_L)=a$ and
$x(\lambda,\xi_R)=b$ for all $\lambda$. We assume that the particle remains
inside the domain, $a<x_p(t)<b$, for all $t$ and perform the transformation
\begin{align} 
    \label{eq:coord_trans}
t &= \lambda \\
x &= \xi + (x_p-\xi_p)
\frac{(\xi-\xi_L)(\xi_R-\xi)}{(\xi_p-\xi_L)(\xi_R-\xi_p)}
\end{align}
with the understanding that $x_p = x_p(\lambda)$
is explicitly time-dependent. 
Following Ref.~\cite{field2009discontinuous}, the transformation obeys four
admissibility criteria: 
(i) $t$ and $\lambda$ label the same time slices,
(ii) $x(\lambda,\xi_p)=x_p(\lambda)$ with $\xi_p$ constant and $\xi_L<\xi_p<\xi_R$,
(iii) $x(\lambda,\xi_L)=\xi_L$ and $x(\lambda,\xi_R)=\xi_R$ identically, and 
(iv) the transformation is invertible on $[\xi_L,\xi_R]$, which holds provided the critical point
\begin{align}\label{eq:xicrit}
\xi_{\rm critical}(\lambda) = \frac{(\xi_p+\xi_L)(\xi_p-x_p) + (x_p-\xi_L)(\xi_R-\xi_p)}{\xi_p - x_p}
\end{align}
lies outside $[\xi_L,\xi_R]$ for all $\lambda$. We verify this numerically for every orbit considered in Sec.~\ref{Sec:Experiments}. In every experiment, $\xi_p$ is chosen equal to the particle's initial physical location, $\xi_p = x_p(0)$, so that the coordinate map is the identity at $\lambda=0$.

After the change of coordinates, Eq.~\eqref{eq:teuk0-1p1-v3} in $(\lambda, \xi)$ coordinates is
\begin{align}\label{eq:teuk0-1p1-v4}
& -\partial_{\lambda\lambda}\psi_{\ell m} + 2\beta\partial_{\lambda\xi}\psi_{\ell m} + A\partial_{\lambda} \psi_{\ell m} + L \partial_{\xi}\partial_{\xi}\psi_{\ell m} \nonumber\\
&\quad+ B\partial_{\xi}\psi_{\ell m} + V\psi_{\ell m} = g_{\ell m}(\lambda,\xi) \,,
\end{align}
where $A$, $L$, and $B$ are given by
\begin{align}\label{eq:ABL}
    A &= - \frac{2s(r-3M)}{r^2}, \qquad L = -\beta^2 + x_\xi^{-2}\\
    B &= \beta_\lambda - \beta \beta_\xi - A\beta + x_\xi^{-1} \partial_{\xi}\left(x_\xi^{-1} \right) - \frac{2s(r-M)}{r^2} x_\xi^{-1}.
\end{align}
Here, $\beta := x_\lambda/x_\xi$ is the shift associated with the coordinate map.
For notational compactness, we will sometimes write partials as, for example, 
$\partial_\xi x = x_{\xi}$. Numerous partial derivatives like $\partial_\lambda x, \partial_\xi x$ and quantities that are constructed using them will be needed.
These derivatives follow directly from Eq.~\eqref{eq:coord_trans}, and 
various useful expressions are given in Ref.~\cite{field2009discontinuous}.

\subsection{Distributional source term due to a particle in eccentric orbit}
\label{Sec:SourceTerm}

We now show how to write Eq.~\eqref{eq:glm} as
\begin{align} \label{eq:glm2}
g_{\ell m}(\lambda,\xi) &=  \tilde{F}_{\ell m}(\lambda) \delta(\xi - \xi_p) + \tilde{G}_{\ell m}(\lambda) \delta^{(1)}(\xi - \xi_p) \nonumber \\
& + \tilde{H}_{\ell m}(\lambda) \delta^{(2)}(\xi - \xi_p) \,,
\end{align}
Here the superscript $(i)$ in $\delta^{(i)}(\xi-\xi_p)$ denotes the number of derivatives of $\delta$ with respect to $\xi$ and $\xi_p$ is the particle's location in the $\xi$ coordinate and is a constant. $\tilde{F}_{\ell m}(\lambda), \tilde{G}_{\ell m}(\lambda), \tilde{H}_{\ell m}(\lambda)$ 
are coefficients that depend on the particle's trajectory, velocity, acceleration and the spin-weighted spherical harmonics evaluated at the particle's location.

We begin by noting that the source term $T$~\footnote{Our definition of $T$ matches the definition in Table 1 of~\cite{Teukolsky:1973ApJ} and Eq. A10 in~\cite{Long:2021ufh}.} appearing in Eq.~\eqref{eq:glm} for the spin-$-2$ Teukolsky equation~\cite{Teukolsky:1973ApJ} is given by~\footnote{Here $\rho$ is the Newman-Penrose spin coefficient, unrelated to $\rho=r/(2M)$ used in Sec.~\ref{Sec:teleportation}.}
\begin{align}
T &= 2 \rho^{-4} T_4, \\
T_4 = &-(\tilde{\Delta}+3 \gamma-\bar{\gamma}+4 \mu+\bar{\mu})(\tilde{\Delta}+2 \gamma-2 \bar{\gamma}+\bar{\mu}) T_{\bar{m} \bar{m}} \nonumber\\
& +(\tilde{\Delta}+3 \gamma-\bar{\gamma}+4 \mu+\bar{\mu})(\bar{\delta}-2 \bar{\tau}+2 \alpha) T_{n \bar{m}} \nonumber\\
& -(\bar{\delta}-\bar{\tau}+\bar{\beta}+3 \alpha+4 \pi)(\bar{\delta}-\bar{\tau}+2 \bar{\beta}+2 \alpha) T_{n n} \nonumber\\
& +(\bar{\delta}-\bar{\tau}+\bar{\beta}+3 \alpha +4 \pi)(\tilde{\Delta}+2 \gamma+2 \bar{\mu}) T_{n \bar{m}} \,.
\end{align}
The Newman-Penrose operators $\tilde{\Delta}$ and $\bar{\delta}$ are given by
\begin{align}
\tilde{\Delta} = n^{\mu}\frac{\partial }{\partial x^{\mu}}, \qquad \bar{\delta} = \bar{m}^{\mu}\frac{\partial}{\partial x^{\mu}} \,.
\end{align}

Definitions for the various quantities appearing in the expression for the source terms can be found in Ref.~\cite{Teukolsky:1973ApJ}. 
The quantities $T_{nm},T_{n\bar{m}}, T_{\bar{m}\bar{m}}$ are obtained by contracting the stress-energy tensor $T^{\alpha\beta}$ of a
point particle with the null tetrads $n^{\mu},\bar{m}^{\mu}$. These tetrad components can be written in the form
\begin{align}
T_{nn} = C_{nn}\delta(r - r_p(t))\delta\left(\theta - \frac{\pi}{2}\right)\delta(\phi - \phi_{p}(t)) \,.
\end{align}
The expression for $T$ when calculated term by term can be written in the form
\begin{align}
    T = c_{ijk}\cdot \delta^{(i)}(r - r_p(t))\delta^{(j)}\left(\theta - \frac{\pi}{2}\right)\delta^{(k)}(\phi - \phi_{p}(t)) \,, \nonumber
\end{align}
where ${i,j,k} \in \{0,1,2\}$ and the summation over $i,j,k$ is implied.
Here the superscripts $(i)$, $(j)$, $(k)$ denote the number of derivatives of $\delta$ with respect to its own argument, i.e., $r$, $\theta$, $\phi$ respectively; this differs from the use of $(i)$ in Eq.~\eqref{eq:glm2}, which denoted derivatives with respect to $\xi$. The quantities
$c_{ijk}$ are the coefficients that appear in front of a particular
combination of delta functions and their derivatives.
The integral appearing in Eq.~\eqref{eq:glm} becomes
\begin{align} \label{eq:glm3}
  g_{\ell m} &= -\frac{4\pi\Delta^{1+s}}{r} c_{ijk}\delta^{(i)}(r - r_p(t))\int {}_s\bar{Y}_{\ell m} \times \\
  &\delta^{(j)}\left(\theta - \frac{\pi}{2}\right)  \delta^{(k)}(\phi - \phi_{p}(t))\sin{\theta}d\theta d\phi \nonumber
\end{align}
The integral over $\theta$ and $\phi$ can be evaluated using the properties
of the delta function. The result is a sum of terms proportional
to $\delta^{(i)}(r - r_p(t))$ with coefficients 
that depend on the values of the spin-weighted spherical harmonics
and their derivatives evaluated at the particle's location.
The resulting lengthy expressions of the coefficients in front
of $\delta^{(i)}(r - r_p(t))$ can be found in Appendix~B of Ref.~\cite{Long:2021ufh}.
From these expressions, we can read off the coefficients
of each Dirac distribution and write the source term as
\begin{align}
 g_{\ell m}(t,r) =  \sum_{i=0}^{2}\sigma^{(i)}_{\ell m}(t) \delta^{(i)}(r - r_{p}(t)) \,,
\end{align}
since only the delta function and its first two radial derivatives appear. In terms of the coefficients $s_i^{-}(t)$ defined in Ref.~\cite{Long:2021ufh},
$\sigma^{(i)}_{\ell m}= -4 \,s_i^-$~\footnote{The factor ``$-4$'' accounts for the choice of Eddington-Finkelstein coordinates $u=t-r_{*}$ and $v=t+r_{*}$ used in Eq. B2 of Ref.~\cite{Long:2021ufh}. In particular, 
note that $-4\partial_u\partial_v=-\partial_t^2+\partial_x^2$.}.

Following the standard formulas, for $s=+2$ the source
is obtained by forming a different set of contractions of the stress-energy
tensor; for example, see Eq.~(A9) of Ref.~\cite{Long:2021ufh}. Carrying out an integral 
analogous to the $s=-2$ case shown in Eq.~\eqref{eq:glm3} again gives a source 
featuring only $\delta(r-r_p)$ and its first two radial derivatives. Their
coefficients are $\sigma^{(i)}_{\ell m}=-4s_i^+$, where $s_i^+$ are
Eqs.~(B4)--(B6) of Ref.~\cite{Long:2021ufh}, and the factor $-4$ has the same origin
as for the $s=-2$ case.

We now transform to $(\lambda,\xi)$ coordinates using the map described in Sec.~\ref{Sec:Coordtrans}.
Define the Jacobian and its value at the particle by
\begin{align}
J(\lambda,\xi) = \left[\partial_\xi r(x(\lambda,\xi))\right]^{-1}, \quad
 J_p(\lambda)  = J(\lambda,\xi_p)\,,
\end{align}
where primes denote $\partial_{\xi}$,
$J'_p =(\partial_\xi J)(\lambda,\xi_p)$, and
$J''_p =(\partial_\xi^2 J)(\lambda,\xi_p)$.
Using $\partial_r=J\partial_\xi$ and the distributional product rule (see Appendix~\ref{sec:DiracRules}) gives
\begin{align}
\delta(r-r_p(t)) 
&= J_p\delta(\xi-\xi_p),   \nonumber\\
\delta'(r-r_p(t))
&=J_p^2\delta'(\xi-\xi_p)-J_pJ'_p\delta(\xi-\xi_p), \nonumber\\
\delta''(r-r_p(t))
&=J_p^3\delta''(\xi-\xi_p)
-3J_p^2J'_p\delta'(\xi-\xi_p) \nonumber\\
&\quad+\left[J_p^2J''_p+J_p(J'_p)^2\right]\delta(\xi-\xi_p).
\end{align}
Here primes on the delta functions denote derivatives with respect to their
arguments.
Substituting these identities into $g_{\ell m}$ yields
\begin{align} \label{eq:source_term1}
\tilde{F}_{\ell m}(\lambda) &= \sigma_{\ell m}^{(0)}(\lambda)J_p - \sigma_{\ell m}^{(1)}(\lambda)J_pJ'_p \nonumber\\
&\quad + \sigma_{\ell m}^{(2)}(\lambda)\left[J_p^2J''_p + J_p(J'_p)^2\right], \nonumber\\
\tilde{G}_{\ell m}(\lambda) &= \sigma_{\ell m}^{(1)}(\lambda)J_p^2 - 3 \sigma_{\ell m}^{(2)}(\lambda)J_p^2J'_p, \nonumber\\
\tilde{H}_{\ell m}(\lambda) &= \sigma_{\ell m}^{(2)}(\lambda)J_p^3.
\end{align}

\subsection{Removing the source's $\delta^{(2)}$ term}
\label{Sec:RemoveSecondDirac}

Our DG scheme's numerical flux modification is applicable to sources proportional to $\delta$~\cite{field2022discontinuous}.
We shall therefore remove the $\delta''$ and $\delta'$ terms in two stages.
First, a distributional change of dependent variable will be applied to
the second-order equation (this section). 
Then, after the first-order reduction, another distributional change will be applied to 
the characteristic variables (Sec.~\ref{RemoveFirstDirac}).

Our goal here is to modify $\psi_{\ell m}$ by a Dirac delta distribution
whose coefficient is chosen such that it cancels the $\delta^{(2)}$ term in the source.
We follow the approach of~\cite{field2022discontinuous}, adapted to the moving coordinates of Sec.~\ref{Sec:Coordtrans}.
After quite a bit of algebra, application of identities of the delta function, and fiddling with the equations,
we do this by defining a new field
\begin{align}
\bar{\psi}_{\ell m}(\lambda,\xi) &= \psi_{\ell m}(\lambda,\xi) - \frac{\tilde{H}(\lambda)}{L(\lambda, \xi_p)} \delta(\xi - \xi_{p}) \,.
\end{align}
One can show that $\bar{\psi}_{\ell m}$ satisfies
\begin{align}\label{eq:psibar_pde}
& -\partial_{\lambda\lambda}\bar{\psi}_{\ell m} + 2\beta\partial_{\lambda\xi}\bar{\psi}_{\ell m}
+ A\partial_{\lambda} \bar{\psi}_{\ell m} + L(\lambda, \xi) \partial_{\xi}\partial_{\xi}\bar{\psi}_{\ell m} \nonumber\\
&\quad+ B\partial_{\xi}\bar{\psi}_{\ell m} + V\bar{\psi}_{\ell m} = S_{\ell m}(\lambda,\xi)
\end{align}
where the resulting source term is
\begin{align}\label{eq:Sdef}
S_{\ell m}(\lambda,\xi)=\bar{F}_{\ell m}(\lambda)\delta(\xi-\xi_p)+\bar{G}_{\ell m}(\lambda)\delta'(\xi-\xi_p) \,,
\end{align}
and the coefficients are (temporarily dropping the $\ell m$ subscripts for clarity)
\begin{align} \label{eq:source_term2}
\bar{F}(\lambda)  &= \tilde{F}(\lambda) + \ddot{H}(\lambda) + (2\beta_\xi(\lambda,\xi_p) - A(\xi_p))\dot{H}(\lambda) \nonumber\\
&\quad+(B'(\lambda,\xi_p) - V(\xi_p) - L''(\lambda, \xi_p)) H(\lambda)\nonumber \,, \\
\bar{G}(\lambda) &= \tilde{G}(\lambda) -2\beta(\lambda,\xi_p)\dot{H}(\lambda) \nonumber\\
&\quad+ (2L'(\lambda, \xi_p) - B(\lambda, \xi_p))H(\lambda) \,. 
\end{align}
where $H(\lambda) = \frac{\tilde{H}(\lambda)}{L(\lambda, \xi_p)}$.
In the above equations, derivatives of $H$ are with respect to $\lambda$ (denoted by an overdot) and derivatives of $L$ and $B$ are with respect to $\xi$ (denoted by a prime).
The quantities $A(\xi_p)$ and $V(\xi_p)$ also depend on 
$\lambda$ through the particle's location $r_p(\lambda)$.

\subsection{Reduction to first-order form}
\label{Sec:First-Order}

For wave-like problems,
the discontinuous Galerkin method we will
introduce in Sec.~\ref{Sec:NumericalScheme} is most readily applicable
to systems in fully first-order form. Toward this end, we introduce two
characteristic variables, 
\begin{align}\label{eq:W_plus_minus}
W^+ &= -\partial_t\bar\psi+\partial_x\bar\psi
     = -\partial_\lambda\bar\psi+(q+\beta)\partial_\xi\bar\psi, \\
W^- &= -\partial_t\bar\psi-\partial_x\bar\psi
     = -\partial_\lambda\bar\psi-(q-\beta)\partial_\xi\bar\psi.\nonumber
\end{align}
Here $q:=x_\xi^{-1}$, so that $\partial_x=q\partial_\xi$ and
$\partial_t=\partial_\lambda-\beta\partial_\xi$.
The variables $W^+$ and $W^-$ are right- and left-moving characteristics,
respectively. In terms of these variables, the first-order system is
\begin{align}\label{eq:teuk0-1p1-first}
\partial_\lambda\bar\psi
&= -\frac{q-\beta}{2q}W^+-\frac{q+\beta}{2q}W^-,\nonumber\\
\partial_\lambda W^+
&= -a_+\partial_\xi W^+ +m_+W^++m_-W^- -V\bar\psi+S,\nonumber\\
\partial_\lambda W^-
&= a_-\partial_\xi W^- +m_+W^++m_-W^- -V\bar\psi+S \,,
\end{align}
where
\begin{align}
a_\pm = q\mp\beta,\quad
m_+ = \frac{2sM}{r^2}, \quad m_-=-\frac{2s(r-2M)}{r^2} \nonumber \,.
\end{align}
This system corresponds to the second-order equation~\eqref{eq:psibar_pde}
provided the constraint $W^+-W^-=2q\partial_\xi\bar\psi$ is satisfied.
In deriving this system we have used the identity
$q_\lambda=\beta q_\xi-q\beta_\xi$, which follows from
$\beta=x_\lambda/x_\xi$, $q=x_\xi^{-1}$, and equality of the mixed
partial derivatives, $x_{\lambda \xi} = x_{\xi \lambda}$.
The system is hyperbolic for $q>0$
and the coordinate speeds of $W^+$ and $W^-$ are $a_+$ and $-a_-$,
respectively. The condition $q>|\beta|$
ensures that the two propagating characteristics travel in opposite
directions and that $L=q^2-\beta^2>0$.

\subsection{Removing the source's $\delta^{(1)}$ term}
\label{RemoveFirstDirac}

The first-order system~\eqref{eq:teuk0-1p1-first} has a source term
$S$ that contains a $\delta'$ distribution (Eq.~\eqref{eq:Sdef}).
This term can be removed by a distributional change of dependent variable.
We introduce the ansatz
\begin{align}
W^+ &= \bar W^+ +\eta_+(\lambda)\delta(\xi-\xi_p),\nonumber\\
W^- &= \bar W^- -\eta_-(\lambda)\delta(\xi-\xi_p),
\end{align}
with $\eta_\pm(\lambda)$ initially undetermined. Since $\xi_p$ is fixed,
only spatial differentiation of the added terms produces $\delta'$.
Substituting into the first-order system gives the $\delta'$ coefficients
$\bar G-a_\pm(\lambda,\xi_p)\eta_\pm$ on the right-hand sides.
Setting these to zero determines
\begin{align}
\eta_+(\lambda)&=\frac{\bar G(\lambda)}{a_+(\lambda,\xi_p)},\qquad
\eta_-(\lambda)=\frac{\bar G(\lambda)}{a_-(\lambda,\xi_p)}.
\end{align}
The remaining $\delta$ terms give the source coefficients $\mathcal F_\pm$,
including the contributions $+a_{\pm,\xi}(\lambda,\xi_p)\eta_\pm$ from
the identity $f(\xi)\delta'(\xi-\xi_p)=f(\xi_p)\delta'(\xi-\xi_p)-f'(\xi_p)\delta(\xi-\xi_p)$.
The transformed system is
\begin{align}\label{eq:teuk0-1p1final}
\partial_\lambda\bar\psi
&= -\frac{q-\beta}{2q}\bar W^+-\frac{q+\beta}{2q}\bar W^-,\nonumber\\
\partial_\lambda\bar W^+
&= -a_+\partial_\xi\bar W^++m_+\bar W^++m_-\bar W^-\nonumber\\
&\quad -V\bar\psi+\mathcal F_+(\lambda)\delta(\xi-\xi_p),\nonumber\\
\partial_\lambda\bar W^-
&= a_-\partial_\xi\bar W^-+m_+\bar W^++m_-\bar W^-\nonumber\\
&\quad -V\bar\psi+\mathcal F_-(\lambda)\delta(\xi-\xi_p),
\end{align}
where
\begin{align}\label{eq:fplus_fminus}
\mathcal F_+(\lambda)
&=\bar F(\lambda)-\dot\eta_+(\lambda)+a_{+,\xi}(\lambda,\xi_p)\eta_+(\lambda)\nonumber\\
&\quad +m_+(\lambda,\xi_p)\eta_+(\lambda)-m_-(\lambda,\xi_p)\eta_-(\lambda),\\
\mathcal F_-(\lambda)
&=\bar F(\lambda)+\dot\eta_-(\lambda)+a_{-,\xi}(\lambda,\xi_p)\eta_-(\lambda)\nonumber\\
&\quad +m_+(\lambda,\xi_p)\eta_+(\lambda)-m_-(\lambda,\xi_p)\eta_-(\lambda).
\end{align}

Here $a_{\pm,\xi}=q_\xi\mp\beta_\xi$, and these derivatives are evaluated at
$\xi_p$ in the source coefficients. Finally, 
we can expand $\dot{\eta}_\pm(\lambda)$ as
\begin{align}
\dot{\eta}_\pm(\lambda) = \partial_\lambda \left(\frac{\bar{G}}{a_\pm} \right) = \frac{a_\pm \dot{\bar{G}} - \bar{G} \dot{a_\pm}}{a_\pm^2} \,,
\end{align}
and compute these time derivatives analytically.
Notice that the source coefficients depend on the worldline through
several time derivatives of the form $x_p'(\lambda)$, $x_p''(\lambda)$, and $x_p'''(\lambda)$.
All derivatives of this type are computed analytically by differentiating the geodesic equations of App.~\ref{App:EccentricOrbits}. 

We now show that the field redefinitions preserve the jump in $\bar\psi_{\ell m}$
required by the particle source. To see this, substituting the redefined
characteristic variables into the constraint
$W^+-W^-=2q\,\partial_\xi\bar\psi_{\ell m}$ gives
\begin{align*}
2q\,\partial_\xi\bar\psi_{\ell m} = \bar W^+-\bar W^- +(\eta_++\eta_-)\delta(\xi-\xi_p) \,.
\end{align*}
The delta term in the constraint therefore arises
from a jump~\footnote{The transformed evolution equations exclude Dirac distributions in
$\bar W^\pm$ at the fixed particle location. Indeed, such contributions would
generate unmatched $\delta'$ terms through the spatial derivatives,
since $a_\pm(\lambda,\xi_p)\ne0$. The barred characteristic fields can
nevertheless have jump discontinuities, whose spatial derivatives balance
the delta sources.} in $\bar\psi_{\ell m}$. Defining
$[[\bar\psi_{\ell m}]]$ as its right-hand limit minus its left-hand limit
at $\xi_p$, we obtain
\begin{align}
\label{eq:psibar_jump}
[[\bar\psi_{\ell m}]]
= \frac{\eta_+(\lambda)+\eta_-(\lambda)}{2q(\lambda,\xi_p)}
= \frac{\bar G(\lambda)}{L(\lambda,\xi_p)},
\end{align}
where we used $a_++a_-=2q$ and $a_+a_-=L$, evaluated at the particle.
The jump condition~\eqref{eq:psibar_jump} agrees with that implied
by the second-order equation~\eqref{eq:psibar_pde}. Indeed, for a piecewise
smooth field with a jump at fixed $\xi_p$, only
$L\partial_\xi^2\bar\psi_{\ell m}$ produces a $\delta'(\xi-\xi_p)$ term.
Matching its coefficient to the source gives
$L(\lambda,\xi_p)[[\bar\psi_{\ell m}]]=\bar G(\lambda)$, recovering
Eq.~\eqref{eq:psibar_jump}
[cf.\ Sec.~II~D of Ref.~\cite{field2009discontinuous}].
Finally, $\psi_{\ell m}-\bar\psi_{\ell m}=H(\lambda)\delta(\xi-\xi_p)$
is supported only at the particle, so the two fields agree away from
$\xi_p$.

\subsection{Matrix form of evolution equations}
\label{Sec:matrix_form}

The first-order system~\eqref{eq:teuk0-1p1final} can be written in matrix form as
\begin{align}
\label{eq:matrix_vector_system2}
\partial_{\lambda}U(\lambda,\xi) = \mathcal{A}\partial_{\xi}U
+ \mathcal{B}U + \mathcal{G}(\lambda)\delta(\xi-\xi_p),
\end{align}
where
\begin{align}
U(\lambda,\xi)&=
\begin{pmatrix}\bar\psi(\lambda,\xi)\\\bar W^+(\lambda,\xi)\\\bar W^-(\lambda,\xi)\end{pmatrix},\\
\mathcal A(\lambda,\xi)&=
\begin{pmatrix}
0&0&0\\
0&-a_+(\lambda,\xi)&0\\
0&0&a_-(\lambda,\xi)
\end{pmatrix},\\
\mathcal B(\lambda,\xi)&=
\begin{pmatrix}
0&-\frac{q-\beta}{2q}&-\frac{q+\beta}{2q}\\
-V&m_+&m_-\\
-V&m_+&m_-
\end{pmatrix},\quad
\mathcal G(\lambda)=
\begin{pmatrix}0\\\mathcal F_+(\lambda)\\\mathcal F_-(\lambda)\end{pmatrix}.
\end{align}
The principal matrix $\mathcal A$ is real and diagonal, so the
system~\eqref{eq:matrix_vector_system2} is symmetric hyperbolic.
Since $\mathcal A\partial_\xi U$ appears on the right-hand side,
the characteristic speeds are the eigenvalues of $-\mathcal A$:
$0$, $a_+$, and $-a_-$.
The condition $q>|\beta|$ gives one right-moving and one left-moving field.

\subsection{Initial data and source activation}
\label{Sec:InitialData}

For the particle-sourced orbital experiments, we prescribe trivial
initial data, $\bar\psi_{\ell m}(0,\xi)=\bar W^\pm(0,\xi)=0$.
These data are incompatible with the jumps required by the fully active
particle source, including Eq.~\eqref{eq:psibar_jump}.
To preserve the jump constraint and reduce start-up transients, we apply
a smooth ramp to the source before performing the field redefinitions:
\begin{align}\label{eq:source_ramp}
\mathcal{T}(\lambda) = \left[1+\exp\left(\frac{\tau}{\lambda}-\frac{\tau}{\tau-\lambda}\right)\right]^{-1}, \qquad 0<\lambda<\tau \,,
\end{align}
with $\mathcal{T}=0$ for $\lambda\le0$ and 
$\mathcal{T}=1$ for $\lambda\ge\tau$. 
The ramp multiplies the source itself~\eqref{eq:glm2}, $\tilde F\to\mathcal{T}\tilde F$, $\tilde G\to\mathcal{T}\tilde G$, $\tilde H\to\mathcal{T}\tilde H$, and the product rule is carried through every time derivative of these quantities that enters $\bar F$, $\bar G$, $H$ and hence $\mathcal{F}_\pm$ in Eq.~\eqref{eq:teuk0-1p1final}.
For example, $\dot{\tilde H}\to\mathcal{T}\dot{\tilde H}+\dot{\mathcal{T}}\tilde H$ and $\ddot{\tilde H}\to\mathcal{T}\ddot{\tilde H}+2\dot{\mathcal{T}}\dot{\tilde H}+\ddot{\mathcal{T}}\tilde H$.
The vanishing of the ramp and its derivatives at $\lambda=0$ makes the initial source and its
required jump compatible with zero initial data.

Applying the ramp before the field redefinitions is important because
multiplying only the final source coefficients $\mathcal F_\pm$ by a
smooth ramp can leave a persistent error in the field's jump.
For the fully active particle source, the required jump is
\begin{align}\label{eq:prescribed_jump}
[[\bar\psi]](\lambda)=j(\lambda)
=\frac{\bar G(\lambda)}{L(\lambda,\xi_p)},
\end{align}
where we suppress the harmonic indices. The first-order evolution
equations enforce the time derivative of this jump condition,
$\partial_\lambda[[\bar\psi]]=\dot j$, leaving its initial value to be
supplied separately.
Let $\bar\psi_{\mathrm{wrong}}$ denote the solution obtained by naively
applying a ramp only to the final source coefficients
$\mathcal F_\pm$. Its jump instead obeys
$\partial_\lambda[[\bar\psi_{\mathrm{wrong}}]]=\mathcal T\dot j$.
With zero initial data, integration by parts gives the constant offset
after the ramp has reached unity, $\lambda\ge\tau$:
\begin{align}\label{eq:jump_activation_offset}
[[\bar\psi_{\mathrm{wrong}}]](\lambda)-j(\lambda)
=-\mathcal T(0)j(0) -\int_0^\tau\dot{\mathcal T}(\eta)j(\eta)\,d\eta.
\end{align}
Equation~\eqref{eq:jump_activation_offset} also gives the jump error for
an impulsive startup without a ramp. In this case, $\mathcal T\equiv1$,
and the offset is $-j(0)$.
Persistent errors of this type were investigated in
Ref.~\cite{Field:2010xn}, related to missing initial jump data in
Ref.~\cite{Jaramillo:2011gu}, and discussed in terms of constraints
introduced by the first-order reduction in Ref.~\cite{field2022discontinuous}.
This persistent jump error arises at the level of the first-order PDE
system, independently of the numerical method used to solve it.
For eccentric orbits, this jump error
can generate spurious radiation as it moves with the particle.

\subsection{Boundary conditions}
\label{Sec:ICandBCs}

At the boundaries we impose radiation boundary conditions, allowing
radiation to leave the finite domain without spurious reflections.
These conditions select the outgoing solution at the right boundary and
the solution propagating toward the horizon at the left boundary.
They are particularly important for the Bardeen--Press equation, where
nonphysical growing solutions can otherwise contaminate numerical
evolutions~\cite{Bishoyi:2026dwl,Long:2021ufh}.
The boundaries are fixed by Eq.~\eqref{eq:coord_trans} and $t=\lambda$,
and so we write $\psi_R(t)=\psi(t,r_R)$ and
$\psi_L(t)=\psi(t,r_L)$, with $f_{R,L}=1-2M/r_{R,L}$ and $r_R=r_b$.

For either spin $s=\pm 2$, the right boundary condition is~\cite{Bishoyi:2026dwl}
\begin{align}\label{eq:outerBC}
W^-(t,\xi_R)&=-\frac{2Ms}{r_R^2}\psi_R(t)\nonumber\\
&\quad-\frac{f_R}{r_R}\int_0^t\Omega_\ell^R(t-t')\psi_R(t')\,dt'.
\end{align}
The kernel $\Omega_\ell^R$ depends on $s$, $\ell$, and $r_R$, while we treat
the left boundary condition differently as described below.

For numerical implementation, the kernel $\Omega_\ell$
is approximated to a prescribed relative tolerance by a rational function
written as a sum of decaying exponentials~\cite{Bishoyi:2026dwl}, each of whose
convolutions with the boundary field satisfies a first-order ODE. Evolving
these auxiliary ODEs alongside the DG system implements the ROBC
accurately and efficiently, with storage and work per timestep proportional
to the number of exponentials. The implementation equations are given in
Sec.~5.1 of Ref.~\cite{Bishoyi:2026dwl}.

\subsubsection{Boundary conditions for the $s=-2$ case}
\label{Sec:BCminus}

We place the left computational boundary sufficiently close to the horizon
that the potential $V$ is zero to machine precision.
Therefore, to an excellent approximation we use the Sommerfeld condition,
\begin{align}
W^+(t,\xi_L)=0 \,,
\end{align}
on the incoming (right-moving) characteristic $W^+$.

At the right boundary, we impose the ROBC~\eqref{eq:outerBC}, with kernels for
$\ell=2,3,8$. For $\ell=2$ and $r_b=120M$, the pole locations and residues
are reported in Table~2 of App.~D of Ref.~\cite{Bishoyi:2026dwl}, with
relative approximation tolerance $\varepsilon=10^{-13}$. We compute the
$\ell=3$ and $\ell=8$ kernels using a similar construction and compression
procedure, with a similar approximation error.
\subsubsection{Boundary conditions for the $s=+2$ case}
\label{Sec:BCplus}

For $s=+2$, moving the left boundary far into the near-horizon region
can expose the evolution to an exponentially growing nonphysical
mode~\cite{Long:2021ufh}. We instead set $x_L=0$, corresponding to
$r_L\simeq2.56M$, and use a horizon-side extension of the
kernel construction of Ref.~\cite{Bishoyi:2026dwl}.
In App.~\ref{App:HorizonKernels}, we show that the incoming characteristic satisfies
\begin{align}\label{eq:innerBCplus}
W^+(t,\xi_L)&=\frac{2sf_L}{r_L}\psi_L(t)\nonumber\\
&\quad-\frac{f_L}{r_L}\int_0^t\Omega_2^L(t-t')\psi_L(t')\,dt'.
\end{align}
For our $(\ell,m)=(2,2)$ mode experiment for circular orbits, this left kernel has 10 poles
and achieves a relative approximation error of about $10^{-12}$.
The right kernel at $r_R=120M$ has 20 poles and an error of about $10^{-13}$.
\subsection{Signal teleportation}
\label{Sec:teleportation}

Asymptotic waveform evaluation (AWE) kernels reconstruct the signal at
an asymptotic boundary from the field recorded at finite radius.
Like the boundary kernels, their exponential-sum approximations can be
implemented as auxiliary ODEs as a post-processing step.

\subsubsection{Future null infinity signal: $s=-2$ case}
\label{Sec:AWEminus}
Suppressing harmonic indices, define the time $u=t-x(r)$ and
let the signal reaching future null infinity be
\begin{equation}
\psi_\infty(u)=\lim_{r\to\infty}\psi\big(u+x(r),r\big) \,.
\end{equation}
Ref.~\cite{Bishoyi:2026dwl} showed that
this waveform can be obtained by
\begin{align}\label{eq:asympwave}
\psi_\infty(u)&=C_\infty\left[\psi_R(t)
+\int_0^t\Phi_\ell^\infty(t-t')\psi_R(t')\,dt'\right],
\end{align}
where $u=t-x_b$, $x_b=x(r_b)$, $r_b=r_R$, $C_\infty=f_R^2$,
and $\Phi_\ell^\infty$ is the AWE kernel.

Our numerical experiments use AWE kernels for $s=-2$ and
$\ell=2,3,8$, teleporting the signal from $r_b=120M$ to
$r_2=2\times10^{15}M$ as a numerical approximation to future null infinity.
For $\ell=2$, the pole locations and residues are reported in Table~4 of
App.~D of Ref.~\cite{Bishoyi:2026dwl}, corresponding to
$\rho_1=r_b/(2M)=60$ and $\rho_2=r_2/(2M)=10^{15}$. This table was
computed in double precision, with an estimated relative approximation
tolerance of $\varepsilon=10^{-12}$. We compute the $\ell=3$ and $\ell=8$
kernels for the same radii using a similar construction and compression
procedure, with the same approximation tolerances.

\subsubsection{The future horizon signal: $s=+2$ case}
\label{Sec:AWEplus}
Define the advanced time $v=t+x(r)$ and the signal reaching the horizon as
\begin{equation}\label{eq:horizon_waveform}
\psi_H(v)=\lim_{r\to2M}\psi\big(v-x(r),r\big) \,.
\end{equation}
For data recorded at $x_L$, App.~\ref{App:HorizonKernels}
derives the horizon signal teleportation formula
\begin{align}\label{eq:horizon_awe}
\psi_H(t+x_L)&=C_H\left[\psi_L(t)
+\int_0^t\Phi_{\ell}^H(t-t')\psi_L(t')\,dt'\right],
\end{align}
where $C_H=(r_L/(2M))^{-2s}$ and $\Phi_{\ell}^H$
is the horizon AWE kernel.
This formula extends the waveform teleportation procedure
of Ref.~\cite{Bishoyi:2026dwl}
to the solution traveling toward the horizon.
For our numerical experiments, the
$\ell=2$, $s=+2$ kernel has 12 poles, with a relative
error of about $10^{-13}$.

\subsection{Energy fluxes at null infinity and the horizon}
\label{Sec:EnergyFlux}

\subsubsection{Flux at future null infinity: $s=-2$}
\label{Sec:FluxInfinity}

One important application of the distributionally sourced wave equation is computing energy luminosities.
Here, we provide a formula for this quantity in terms of our system variables.
To obtain the power (``total energy flux'') due to gravitational wave emission from the binary, we find
the Teukolsky function $\psi_{\ell m}$ at null infinity, and compute the energy flux using the formula
\begin{align}\label{eq:flux_integral}
\frac{dE}{dt} = 
\frac{1}{4\pi} \sum_{\ell m} \left| \int_{-\infty}^{t} \psi_{\ell m}^\infty(t') dt' \right|^2
= \sum_{\ell m} \dot E^{\ell m} \,,
\end{align}
where we have defined the mode-by-mode flux $\dot E^{\ell m}$ as the single $(\ell,m)$ 
term of Eq.~\eqref{eq:flux_integral}. 
For the equatorial orbits considered in this paper, $\dot E^{\ell,-m}=\dot E^{\ell m}$,
and the $m\neq0$ entries in Table~\ref{tab:fluxes_eccentric} sum the $m$
and $-m$ contributions. The circular benchmarks quote a single $m=2$ mode.
Numerically, we represent the teleported
signal $\psi_{\ell m}^\infty(t)$ at $\mathscr{I}^+$ by a piecewise-cubic Hermite 
interpolant and integrate it exactly, which yields the antiderivative at arbitrary 
times rather than only at the time steps. This also allows averaging windows
to exactly span an integer number of radial periods.

\subsubsection{Flux absorbed by the horizon: $s=+2$}
\label{Sec:FluxHorizon}

For a circular orbit, $\psi_H^{\ell m}\propto e^{-i\omega v}$, with
$\omega=m\sqrt{M/r_p^3}$. For $m\ne0$, the time-averaged energy flux
absorbed by the horizon is
\begin{equation}\label{eq:horizon_flux}
\dot E_H^{\ell m}
=\frac{|\psi_H^{\ell m}(v)|^2}
{2^{14}\pi M^8\left[\omega^2+(4M)^{-2}\right]} \,,
\end{equation}
which comes from Eq.~(5.20) of Ref.~\cite{Poisson:2004cw},
specialized to Schwarzschild and expressed in our field normalization and
tetrad convention.\footnote{Poisson uses $\Psi=-\psi_0^{\mathrm{HH}}$,
where HH denotes the Hartle--Hawking tetrad, whereas our master field is
constructed from the Kinnersley-tetrad. Equation~(5.6) of
Ref.~\cite{Poisson:2004cw} gives the conversion between the two tetrads.}

\section{The discontinuous Galerkin method}
\label{Sec:NumericalScheme}

Discontinuous Galerkin (DG) methods are especially well-suited for solving 
Eq.~\eqref{eq:matrix_vector_system2} and, more broadly, problems 
with Dirac delta distributions.
The DG method solves the weak form of the problem, a natural
setting for the delta distribution, and
the solution's non-smoothness can be 
``hidden'' at an interface between subdomains.

Our numerical scheme is based on the one described in
Refs.~\cite{field2009discontinuous,field2022discontinuous}
for solving one-dimensional wave-like equations written in
fully first-order form with source terms proportional to a
Dirac delta distribution and its derivative(s). 
As such, we only summarize the key steps in the discretization
and refer interested readers to those references for the details.

We partition the spatial domain into $K$ non-overlapping
subdomains defined by the
partition points $\xi_L = \xi_0 < \xi_1 < \dots < \xi_K = \xi_R$
and denote $\mathsf{D}^j = [\xi_{j-1},\xi_j] $ as
the $j^{\rm th}$ subdomain. In this one-dimensional setup,
the points $\{\xi_i\}_{i=1}^{K-1}$ locate the internal
subdomain interfaces, and we require one of them to be
the location of the Dirac distribution.  Since we are solving a
one-dimensional problem, the subdomains are line segments and
neighboring subdomains will intersect at a point. 
We note that by using our time-dependent coordinate transformation~\eqref{eq:coord_trans},  
hiding the Dirac distribution within a subdomain interface
is always possible, even for cases where $r_p(t)$ is 
not constant~\cite{field2009discontinuous}.

In each subdomain,
all components of the solution vector $U$ and matrices $\mathcal{A}$ and $\mathcal{B}$
are expanded in a polynomial basis, which are taken
to be degree-$N$ Lagrange interpolating polynomials 
$\{ \ell_i(\xi) \}_{i=0}^N$ defined from $N+1$ Legendre-Gauss-Lobatto (LGL) nodes.
The time-dependent coefficients of this
expansion (e.g., on subdomain $j$: $\psi_{22}^j(\lambda,\xi) = \sum_{i=0}^N \psi_{22}^i(\lambda) \ell_i(\xi)$)
are the unknowns we solve for.
Products of terms arising in Eq.~\eqref{eq:matrix_vector_system2}
are represented through pointwise products of the interpolating
polynomials at the LGL nodal points.

On each source-free subdomain, we follow the standard DG recipe by
requiring the residual
\begin{equation}
R_j(\lambda,\xi)=\partial_\lambda U^j
-\mathcal A^j\partial_\xi U^j-\mathcal B^j U^j
\end{equation}
to satisfy
\begin{equation}\label{eq:DG_1}
\int_{\mathsf D^j}R_j\ell_i^j\,d\xi
=\left[(F^j-F^*)\ell_i^j\right]_{\xi_{j-1}}^{\xi_j}
\end{equation}
for all basis functions, $i=0,1,\ldots,N$. Superscript $j$ denotes
quantities approximated by Lagrange interpolating polynomials.
Here $F(U)=-\mathcal A U$ is the physical flux and $F^*$ is the
numerical flux. 

We use an upwind numerical flux, which takes each characteristic field
from the side of the interface from which it propagates. This follows the
approach of Ref.~\cite{field2009discontinuous}, where a modified upwind flux
successfully treats distributional particle sources in particle-adapted
coordinates. Let $U^L$ and $U^R$ denote the boundary values of the numerical
solution in the subdomains to the left and right of the interface, respectively.
Since $\bar W^+$ and $\bar W^-$ propagate with speeds $a_+>0$
and $-a_-<0$, respectively, the flux is
\begin{equation}\label{eq:upwind_flux}
F^*(U^L,U^R)=
\begin{pmatrix}
0\\
a_+\bar W^+_L\\
-a_-\bar W^-_R
\end{pmatrix}.
\end{equation}
The coefficients $a_\pm$ are evaluated at the interface, where they are
continuous under the smooth map~\eqref{eq:coord_trans}.

With a non-zero source term proportional to a Dirac delta distribution, 
the numerical flux evaluated at the interface $\xi=\xi_p$
is modified to incorporate the particle source.
The form of these new terms was derived in Ref.~\cite{field2009discontinuous} and
later extended in Refs.~\cite{field2022discontinuous,Vishal:2023fye}. 
With our flux convention, the characteristic splitting of
Ref.~\cite{Vishal:2023fye} gives
\begin{subequations}\label{eq:NumericalFluxModified}
\begin{align}
\left(F^*\right)^{k_{p+1}}_{\text{left, modified}}
&=\left(F^*\right)^{k_{p+1}}_{\text{left}}+P^+\mathcal G(\lambda),\\
\left(F^*\right)^{k_p}_{\text{right, modified}}
&=\left(F^*\right)^{k_p}_{\text{right}}-P^-\mathcal G(\lambda).
\end{align}
\end{subequations}
Here $P^+=\mathrm{diag}(0,1,0)$ selects the right-moving $\bar W^+$,
and $P^-=\mathrm{diag}(0,0,1)$ selects the left-moving $\bar W^-$.
The opposite signs account for the lower and upper endpoints in
Eq.~\eqref{eq:DG_1}: the right subdomain receives $+P^+\mathcal G$
and the left subdomain receives $+P^-\mathcal G$, giving the full
delta source when the two contributions are added.

We note that the integrals appearing in Eq.~\eqref{eq:DG_1} can be pre-computed 
on a reference interval in terms of mass and differentiation matrices, leading to a
coupled system of ordinary differential equations (see Eq.~(47) of
Ref.~\cite{field2009discontinuous}) that can be integrated in time 
using a fourth-order Runge--Kutta scheme.
A Courant-Friedrichs-Lewy condition restricts the largest stable timestep, which
for our particle-adapted coordinate system we point out has a scaling like
$\Delta t_{\rm max} \propto  1/\alpha_{\rm max}$,
where $\alpha_{\rm max} = \max_{\xi} \left(|\beta+q|,|q-\beta|\right)$
is the maximum wavespeed over the entire computational grid at time $\lambda$.
The proportionality factor also depends on the DG spatial grid.
Finally, the global solution is taken to be a direct sum of the local solutions defined on each subdomain,
$U_h(\lambda, \xi) = \bigoplus_{j=1}^K U_j(\lambda, \xi)$.

\section{Numerical experiments}
\label{Sec:Experiments}
In this section, we conduct various numerical experiments to benchmark the results from our code with those available in the literature \cite{Benedict:2012ve,Hopper:2010,BHPToolkit}.
Sec.~\ref{Subsec:PriceTails} verifies the late-time power-law decay (i.e., Price tails) of the homogeneous solution on a Schwarzschild background in the
particle-adapted coordinates.
In Sec.~\ref{Subsec:Pointparticlefluxes}, we compute energy fluxes and waveforms from
circular and eccentric orbits.
The numerical experiments documented in this section set the mass of the primary black hole to $M = 1$.

\subsection{Price tails on a Schwarzschild background}
\label{Subsec:PriceTails}

At late times, perturbations of a Schwarzschild black hole
exhibit Price tails with known power-law decay. For the $s=-2$, $\ell=2$ mode
and the initial data given by
\begin{align}\label{eq:ID1}
\psi(0,\xi)=0,\quad W^+(0,\xi)=W^-(0,\xi)
=\frac{e^{-\frac12\left(\frac{\xi-\mu}{\sigma}\right)^2}}
{\sqrt{2\pi\sigma^2}},
\end{align}
the theoretical late-time decay is
$t^{-7}$ at fixed radius and $t^{-6}$ at $\mathscr{I}^+$.
In Ref.~\cite{Bishoyi:2026dwl} (Sec.~5.2), these rates were recovered with our DG solver in static coordinates,
using the same radiation outer boundary conditions and asymptotic waveform evaluation methods summarized in Sec.~\ref{Sec:ICandBCs} and Sec.~\ref{Sec:teleportation}, respectively. Here we repeat the experiment of Ref.~\cite{Bishoyi:2026dwl}
in the time-dependent coordinates of
Sec.~\ref{Sec:Coordtrans} to check that the expected physical decay is unchanged
using a particle-adaptive coordinate system.
We evolve these initial data (setting $\mu = 30$ and $\sigma = 10$) with the particle source set to zero, but using a nontrivial particle-adapted coordinate map built from a fiducial eccentric geodesic.
We solve on $\xi \in [-102.123, 128.1550748878115]$ with $K=148$ subdomains, with $K/2$ on each side of the particle. On each subdomain, the solution is approximated by a polynomial of degree $N=10$.

\begin{figure}[!htbp]
    \centering
    \includegraphics[width=1.0\columnwidth]{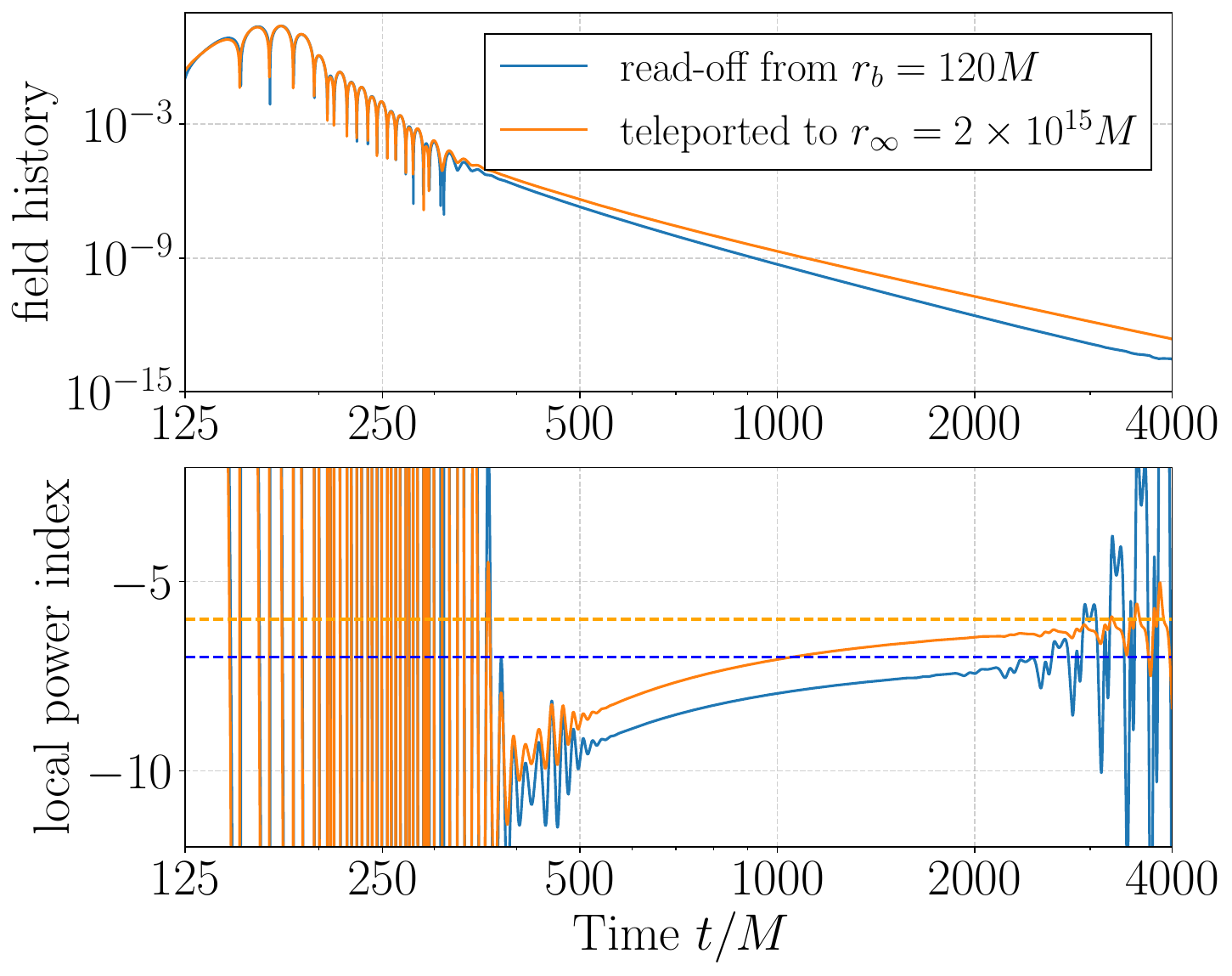}
    \caption{\textbf{Top panel}. Quasinormal ringing and decay tails. Each curve
    corresponds to power-law decay. The time shift for the asymptotic
    waveform has not been included. At late times,
    the solution is dominated by numerical error.
    \textbf{Bottom panel}. We compute the local power index $p(t)=d\log|\psi|/d\log t$ for signals
    recorded at $r_1 = r_b = 120M$ (blue) and teleported to
    $r_2 = r_\infty = 2\times 10^{15}M$ (orange). 
    The dashed blue and orange lines mark the expected asymptotic 
    values $p=-7$ (finite radius) and $p=-6$ ($\mathscr{I}^+$), respectively.
    The fiducial eccentric orbit for this simulation uses orbital parameters $(e,p) = (0.188917,7.50478)$.}
    \label{fig:homogeneous_soln}
\end{figure}

Figure~\ref{fig:homogeneous_soln} shows the field recorded at $r_b=120M$, the waveform teleported to $r_\infty=2\times10^{15}M$, and their local power indices for comparison with the expected decay rates. The top panel shows the quasinormal ringing and decay tails. At late times ($t \approx 2000M$), the solution is dominated by numerical error, but we can clearly see
the numerical solution approach the expected decay rates up until 
that time. 

\subsection{Waveforms and fluxes from a point particle}
\label{Subsec:Pointparticlefluxes}

We now include the distributional source and compare energy fluxes from circular and eccentric orbits with results from the literature. 

\subsubsection{Circular orbits}
\label{Subsubsec:circular}

We first consider $s=-2$ for a circular orbit with eccentricity $e=0$
and semilatus rectum $p=10$. We solve Eq.~\eqref{eq:matrix_vector_system2} 
on a physical domain
$\xi \in [-102.234, 128.1550748878115]$ partitioned into $74$ subdomains.
On each subdomain, we approximate the solution with a polynomial of degree $N=16$.
We set the final time $T=4000M$ and the time step $\Delta t = 0.0111M$.
We use the trivial initial data and smooth source activation
described in Sec.~\ref{Sec:InitialData}, with ramp duration
$\tau=600M$ in Eq.~\eqref{eq:source_ramp}.

We first remark on potential sources of error in our numerical experiments. The first is the inconsistency between the initial data and the source term,
which we have already discussed in Sec.~\ref{Sec:InitialData}. In particular,
this leads to an initial burst of junk radiation, which will propagate away over long enough times.
The second is the error associated with the numerical approximations of the radiation boundary condition and the teleportation kernel, 
which has been discussed in detail in Ref.~\cite{Bishoyi:2026dwl}. In particular, our kernels are accurate to about $10^{-13}$, which is approximately 
the relative accuracy we can expect for our waveforms and fluxes.
The third is the error associated with the DG method itself, which can be reduced by increasing the number
of subdomains and/or the polynomial degree $N$. The fourth is the error associated with the time integration scheme, which can be reduced by
decreasing the time step $\Delta t$.

\begin{figure}[!htbp]
    \centering
    \includegraphics[width=\columnwidth]{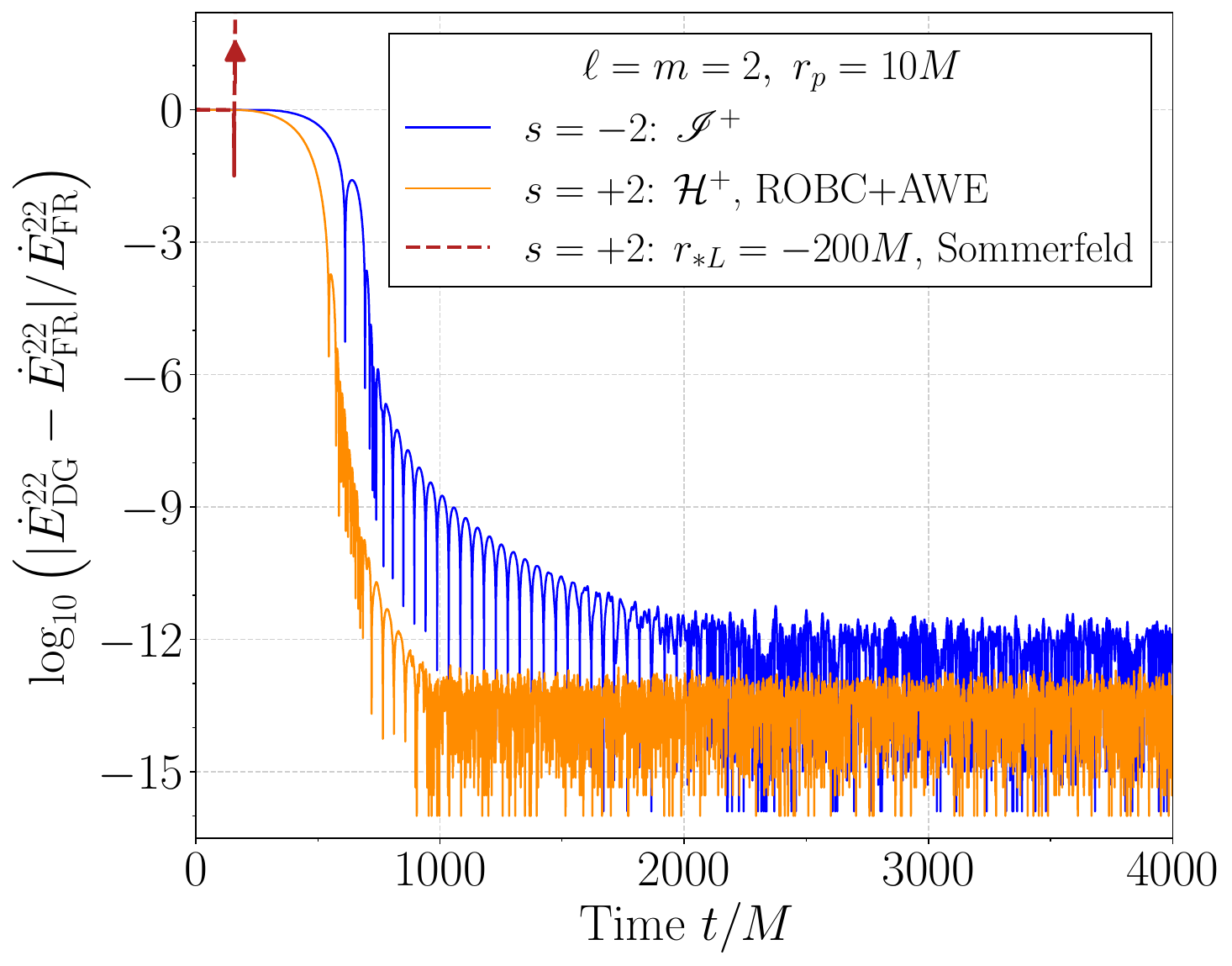}
    \caption{Relative flux errors for a circular orbit at $r_p=10M$,
    $\ell=m=2$. Each curve uses its own
    frequency-domain reference value for the energy flux at $\mathscr I^+$,
    $\dot E_{FR}^{\infty,22}=2.6843977395510616\times10^{-5}$, or at the horizon,
    $\dot E_{H,FR}^{22}=5.65413873453693\times10^{-9}$.
    Blue: the $s=-2$ energy flux at $\mathscr I^+$, extracted from
    $r_b=120M$. Orange: the $s=+2$ horizon flux recovered by AWE from
    $x_L=0$. Dashed red: the same horizon flux diagnostic at $x=0$ when the left
    boundary is moved to $x_L=-200M$ and supplied with a Sommerfeld
    condition. The arrow indicates runaway growth. This highlights
    the importance of boundary placement and kernels for stable evolution,
    and of signal teleportation for accurate flux extraction.
    }
    \label{fig:circular_fluxes}
\end{figure}

In this experiment, we consider the numerical computation of the $(2,2)$-mode energy flux $\dot{E}_{DG}^{22}$ from a particle in 
circular orbit located 
at $\xi = 12.77258872223978$ (which corresponds to $r_p = 10$ in $r$ coordinates). In Fig.~\ref{fig:circular_fluxes}, we plot the relative error in energy flux as a function of time computed as
\begin{align}
\epsilon(t) = \frac{|\dot{E}_{DG}^{\infty, 22} - \dot{E}_{FR}^{\infty,22}|}{\dot{E}_{FR}^{\infty,22}},
\end{align}
where $\dot E_{FR}^{\infty,22}$ is the frequency-domain (FR) reference value.
The blue curve in Fig.~\ref{fig:circular_fluxes} shows the error settling
near $10^{-12}$ around $t=2000M$, after junk radiation has left the domain.

\begin{figure}[!htbp]
    \centering
    \includegraphics[width=1.0\columnwidth]{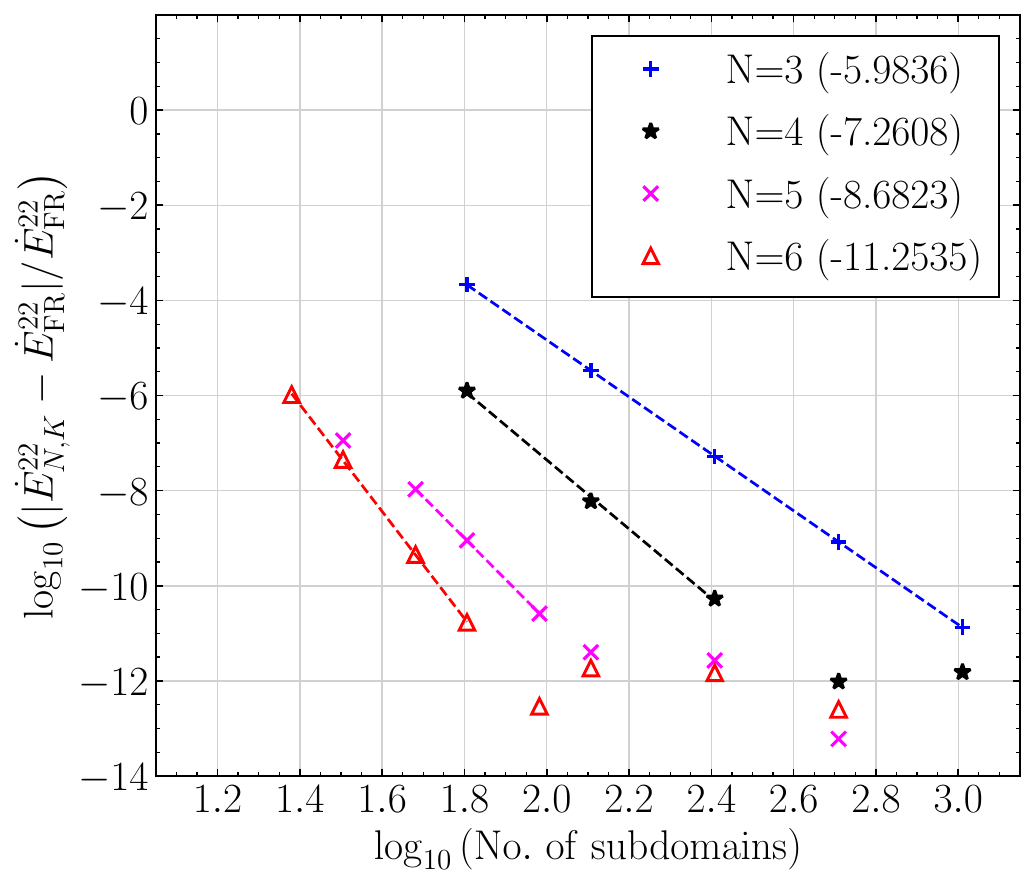}
    \caption{Convergence of numerically computed energy fluxes from a particle in circular orbit at $r_p = 10M$ 
    on Schwarzschild. Relative errors in the $(2,2)$-mode energy flux are computed with our time-domain solver
     ($\dot{E}_{\mathrm{N,K}}^{22}$) and compared with a frequency domain solver $\dot{E}_{\mathrm{FR}}^{22} 
     = 2.6843977395510616 \times 10^{-5}$. We consider convergence by increasing the number of subdomains $K$ 
     for approximating polynomial of degree $N=3$ (blue plus), $N=4$ (black asterisk), $N=5$ (purple cross), and 
     $N=6$ (red triangle). For fixed $N$, we fit the relative error to a power law $E\propto K^{-p}$; the fitted 
     slopes $-p$ are shown in the legend. The measured orders $p$ exceed the standard DG rate $N+1$, demonstrating 
     superconvergence of the energy flux at future null infinity over the fitted ranges.}
    \label{fig:fluxconvergence}
\end{figure}

Finally, Fig.~\ref{fig:fluxconvergence} shows the convergence of the
computed energy flux at $t=3000M$, after the initial junk radiation has left
the domain. For each fixed polynomial degree $N$, we increase the number of
subdomains $K$ while keeping the timestep $\Delta t=0.01111M$ fixed.
Under this $h$-refinement, the numerical error is expected to decrease as
$E\propto K^{-(N+1)}$. For sufficiently smooth solutions, exponential
convergence is instead expected under $p$-refinement, with $K$ fixed and $N$
increased. Ref.~\cite{Vishal:2025} reports a superconvergent $2N+1$ rate for
a closely related scalar Teukolsky DG solver, arising at Radau outflow points
with an upwind numerical flux on a uniform mesh.
The fitted convergence orders in Fig.~\ref{fig:fluxconvergence}
are $5.98$, $7.26$, $8.68$, and $11.25$ for $N=3,4,5,6$, respectively.
These exceed the standard DG order $N+1$, demonstrating superconvergence
of the circular-orbit energy flux over the tested refinement ranges.
At finer resolutions, the errors cease to decrease systematically,
limiting the range available for estimating the convergence order.

\subsubsection{Horizon fluxes from $s=+2$ perturbations}
\label{Subsubsec:horizonflux}

We now evolve the same circular orbit setup with $s=+2$ and $\ell=m=2$.
The left boundary is $x_L=0$ and the right boundary remains at $r_R=120M$,
with the two exact outgoing boundary conditions of Sec.~\ref{Sec:BCplus}
used at the left and right sides of the computational domain.
We use $N=16$, six subdomains
to the left of the particle and 42 to its right, $\Delta t=0.005M$, and
$T=4000M$, with the same zero initial data and $600M$ source ramp.

The method of Sec.~\ref{Sec:AWEplus} converts the left-boundary field
into $\psi_H$, from which we compute the energy flux 
into the black hole from Eq.~\eqref{eq:horizon_flux}.
The orange curve in Fig.~\ref{fig:circular_fluxes} agrees with the
frequency-domain reference after junk radiation has left the domain. 
Importantly, the simulation is stable.

This experiment demonstrates stable direct evolution of the
$s=+2$ Bardeen--Press equation with Boyer--Lindquist time slicing,
despite the exponentially growing nonphysical component reported in
Refs.~\cite{Long:2021ufh,Burko:2016uvr}. For comparison, moving the left
boundary to $x_L=-200M$ and imposing a Sommerfeld boundary condition
excites an exponentially growing mode where the simulation crashed at
$t=257.2M$.

\subsubsection{Eccentric orbits}
\label{Subsubsec:eccentric}

We return to $s=-2$ and consider an eccentric orbit.
This experiment tests the particle-adapted coordinate map and fully generic source terms derived in Secs.~\ref{Sec:RemoveSecondDirac}--\ref{RemoveFirstDirac}.
We will consider an orbit with semilatus rectum $p = 8.75455$
and $e = 0.764124$. Specific details about the trajectory computation
are given in App.~\ref{App:EccentricOrbits}.

\begin{figure*}[!htbp]
    \centering
    \includegraphics[width=0.80\columnwidth]{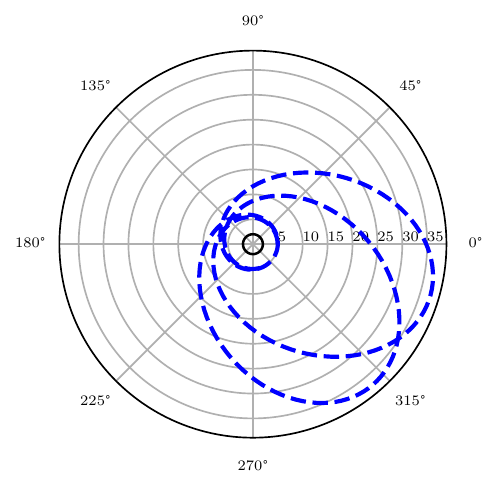}
    \hfill
    \includegraphics[width=1.20\columnwidth]{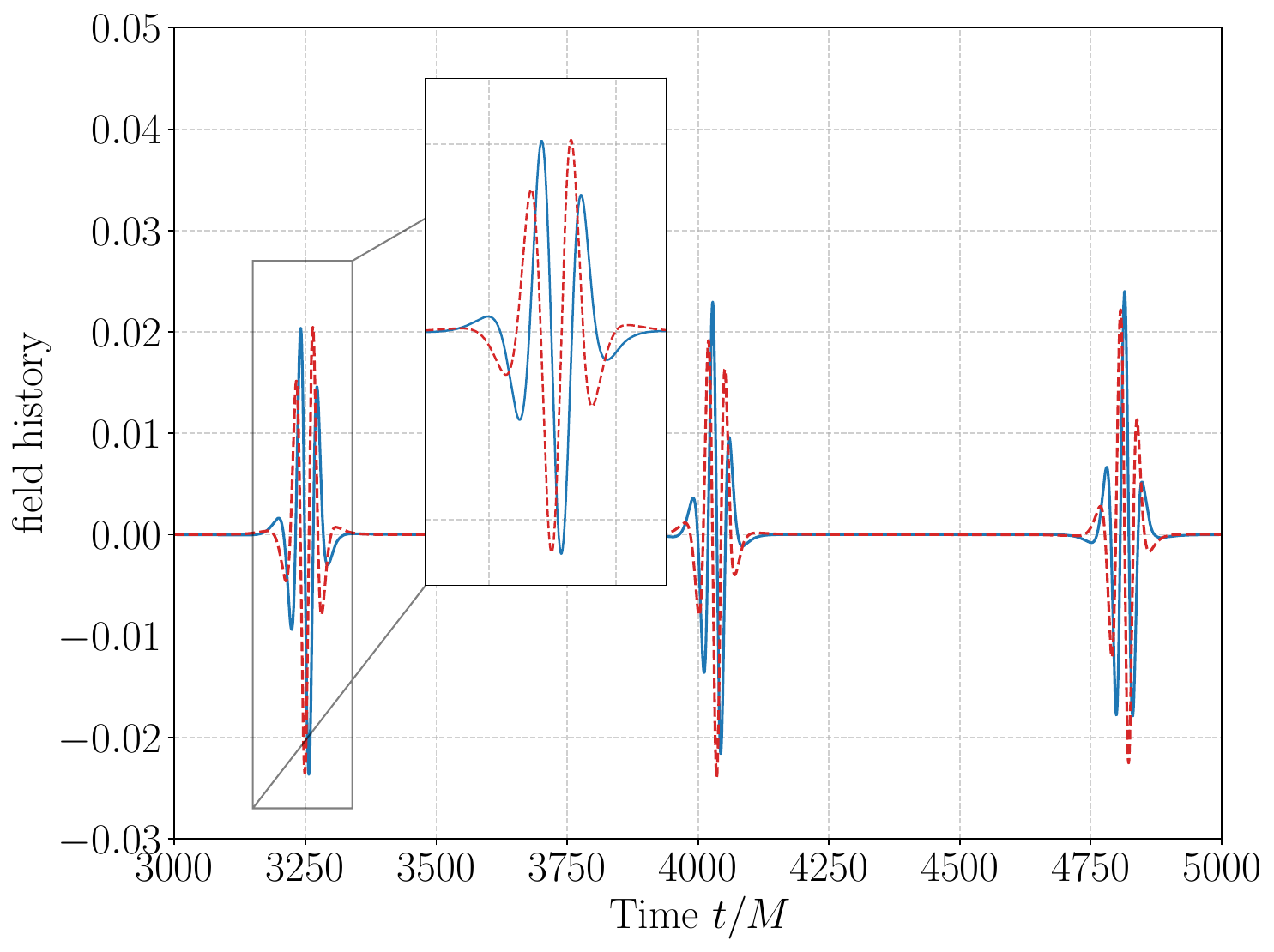}
    \caption{Eccentric-orbit trajectory and waveform at null infinity. \textbf{Left panel:} The blue curve depicts a highly eccentric and near-separatrix geodesic
     trajectory with parameters $(e,p)= (0.764124,8.75455)$. The solid black circle at the center depicts the event horizon. \textbf{Right panel:} The solid blue line 
     and the dashed red line are the real and imaginary parts of the solution $\psi_{22}$
    at null infinity. The inset zooms in on the periastron pulse near $t=3257M$.}
    \label{fig:circular_eccentric_waveforms}
\end{figure*}

The physical domain $\xi \in [-102.6099, 128.1550748878115]$ is partitioned into $74$ subdomains and on each subdomain we approximate the
solution with a polynomial of degree $N=16$. For this orbit, $r_p$ ranges from $4.9625M$ to $37.115M$, so $x_p$ sweeps $\approx 37.1M$ in the tortoise coordinate. 
We have verified numerically that the admissibility criteria of Sec.~\ref{Sec:Coordtrans} hold throughout the orbit. Over the orbit, $x_\xi$ ranges from $0.355$ to $1.645$ 
on $\xi\in[\xi_L,\xi_R]$, which controls both the effective resolution near the particle and the CFL-limited timestep (Sec.~\ref{Sec:NumericalScheme}). We set the final 
time $T=6000M$ and the time step $\Delta t = 0.0111M$. We again supply trivial initial data and turn on the source term smoothly with a ramp-up function as described in 
Sec.~\ref{Subsubsec:circular} to prevent Jost junk solutions which might appear when using inconsistent initial data. In our computational grid, the particle is located 
at $\xi = 5.748353030062024$ (which corresponds to $p = 4.962547984M$ in $r$ coordinates).

Figure~\ref{fig:circular_eccentric_waveforms} shows the orbit (left)
and the real and imaginary parts of the resulting $(\ell,m)=(2,2)$ waveform
at $\mathscr{I}^+$ (right). We recover the asymptotic waveform by teleporting
the field recorded at $r_b=120M$ to $r_\infty=2\times10^{15}M$, using the
procedure of Sec.~\ref{Sec:teleportation}. The extraction radius lies outside
the apastron, $r_{\rm apo}\approx37.1M$, so the region required for
teleportation is source-free.

We now compute an orbit-averaged energy flux
\begin{align}
    \langle \dot{E}_{\ell m}^{\infty}(t) \rangle = \frac{1}{T_2 - T_1} \int_{T_1}^{T_2} \dot{E}_{\ell m}^{\infty}(t) dt, \quad T_2 -T_1 = 3 T_r,
\end{align}
where $T_1$ and $T_2$ are the times corresponding to the start and end of the three radial periods, and $\dot{E}_{\ell m}^{\infty}$ is computed 
from the waveform using Eq.~\eqref{eq:flux_integral}.
We begin averaging at $T_1 \approx 2600 M$, after the start-up transients have decayed
below the $10^{-10}$ level needed for our high-accuracy flux comparison.
We then compare $\langle \dot{E}_{\ell m}^{\infty}(t) \rangle$ with frequency-domain reference results.
For a single $(\ell,m)$ mode, $|\dot E_{\ell m}^{\infty}(t)|$ contains only harmonics of the radial frequency $\Omega_r$, so averaging over an integer number of radial periods $T_r$ is exact.

The results shown in Table~\ref{tab:fluxes_eccentric} compare the $(2,2)$, $(2,1)$, $(2,0)$, $(3,3)$ and $(8,8)$ flux measurements at $\mathscr{I}^+$
from the DG scheme and the frequency domain solver from Refs.~\cite{Benedict:2012ve,Hopper:2010}. 
For the $m\neq0$ modes we obtain relative errors between $2.1\times10^{-13}$ and $1.4\times10^{-11}$. The $(2,0)$ mode has a relative error of $4.7\times10^{-9}$, but 
its flux is about four orders of magnitude smaller than that of the $(2,2)$ mode; in absolute terms, $|\dot E^{\ell m}_{\rm DG}-\dot E^{\ell m}_{\rm FR}|\lesssim1.2\times10^{-16}$
for every mode in the table.

We found that computing orbit-averaged fluxes to high accuracy requires controlling many error sources such as source activation (Sec.~\ref{Sec:InitialData}), accuracy of the 
particle trajectory (Appendix~\ref{App:EccentricOrbits}), waveform integration and averaging endpoints (Sec.~\ref{Sec:EnergyFlux}), and residual junk radiation from incorrect initial data. 
Additionally, time integration of the waveform (cf. Eq.~\eqref{eq:flux_integral}) can retain a constant offset from start-up radiation even after the transients have decayed. This offset 
must be removed before computing the flux, which can be done by using the expected orbital quasi-periodicity of the integrated waveform or, for $m=0$, requiring its mean over a radial period to vanish.

\begin{table}[!htbp]
\begin{tabular}{cccc}
\hline
\multicolumn{1}{|c|}{($\ell$,m)} &
  \multicolumn{1}{c|}{Alg.} &
  \multicolumn{1}{c|}{Energy Flux ($\dot{E}^{\ell m}/ \mu^2$)} &
  \multicolumn{1}{c|}{Relative Error} \\ \hline
\multicolumn{1}{|c|}{(2,2)} &
  \multicolumn{1}{c|}{\begin{tabular}[c]{@{}c@{}}FR\\ DG\end{tabular}} &
  \multicolumn{1}{c|}{\begin{tabular}[c]{@{}c@{}}$1.5596771720918700\times 10^{-4}$\\ $1.559677172091546\times 10^{-4}$\end{tabular}} &
  \multicolumn{1}{c|}{$2.1\times 10^{-13}$} \\ \hline
\multicolumn{1}{|c|}{(2,1)} &
  \multicolumn{1}{c|}{\begin{tabular}[c]{@{}c@{}}FR\\ DG\end{tabular}} &
  \multicolumn{1}{c|}{\begin{tabular}[c]{@{}c@{}}$1.1533805409178684\times 10^{-6}$\\ $1.153380540915316\times 10^{-6}$\end{tabular}} &
  \multicolumn{1}{c|}{$2.2\times 10^{-12}$} \\ \hline
\multicolumn{1}{|c|}{(2,0)} &
  \multicolumn{1}{c|}{\begin{tabular}[c]{@{}c@{}}FR\\ DG\end{tabular}} &
  \multicolumn{1}{c|}{\begin{tabular}[c]{@{}c@{}}$1.2748619631660547\times 10^{-8}$\\ $1.2748619571331175\times 10^{-8}$\end{tabular}} &
  \multicolumn{1}{c|}{$4.7\times 10^{-9}$} \\ \hline
\multicolumn{1}{|c|}{(3,3)} &
  \multicolumn{1}{c|}{\begin{tabular}[c]{@{}c@{}}FR\\ DG\end{tabular}} &
  \multicolumn{1}{c|}{\begin{tabular}[c]{@{}c@{}}$3.7150768385838201\times 10^{-5}$\\ $3.715076838573959\times 10^{-5}$\end{tabular}} &
  \multicolumn{1}{c|}{$2.7\times 10^{-12}$} \\ \hline
\multicolumn{1}{|c|}{(8,8)} &
  \multicolumn{1}{c|}{\begin{tabular}[c]{@{}c@{}}FR\\ DG\end{tabular}} &
  \multicolumn{1}{c|}{\begin{tabular}[c]{@{}c@{}}$1.7410634041818829\times 10^{-7}$\\ $1.741063404205753\times 10^{-7}$\end{tabular}} &
  \multicolumn{1}{c|}{$1.4\times 10^{-11}$} \\ \hline
\end{tabular}
    \caption{Mode-by-mode energy fluxes from an eccentric orbit around a Schwarzschild black hole. The table compares our time-domain solver
    results (Alg.=DG) with frequency-domain (FR) results (Alg.=FR) taken from Refs.~\cite{Benedict:2012ve,Hopper:2010}, computed using the method of extended homogeneous solutions.
    Relative errors are computed as $|\dot{E}^{\ell m}_{\rm DG} - \dot{E}^{\ell m}_{\rm FR}| / |\dot{E}^{\ell m}_{\rm FR}|$. To showcase our code for a variety of
    configurations, we consider different $m$ harmonic modes. For all modes the particle is located at $\xi = 5.748353030062024$. Here $\mu = m_p/M$ is the mass ratio of the secondary to the primary, and 
$\dot E^{\ell m}$ includes both $\pm m$ contributions for $m>0$, which are equal by equatorial symmetry.
    }
    \label{tab:fluxes_eccentric}
\end{table}

\section{Summary and future work}
\label{Sec:Summary}

We have developed a time-domain discontinuous Galerkin (DG) solver for the
Teukolsky equation in the Schwarzschild limit ($a=0$), also known
as the Bardeen--Press equation, sourced by a small compact object on an
eccentric orbit around the black hole.
Two successive distributional
field redefinitions remove the first and second derivatives of the Dirac
delta from the source, leaving a delta distribution that is incorporated
through a modification in the DG method's numerical flux. 
A particle-adapted coordinate map keeps
the source at a subdomain interface while retaining Boyer--Lindquist time
slicing. The evolved fields remain smooth within each subdomain, allowing
spectral accuracy up to the particle on either side of its worldline.
Finally, and importantly,
radiation outer boundary conditions suppress a spurious (unphysical), boundary-induced
incoming mode for $s=-2$, while asymptotic waveform evaluation kernels recover the signal at
future null infinity and, for $s=+2$, at the horizon from data at a finite radius.

Our numerical experiments test the moving-coordinate evolution and the
treatment of the gravitational source. In the homogeneous problem, we
recover the expected Price-tail behavior at finite radius and at future
null infinity using a time-dependent coordinate map. For a circular orbit,
the computed energy flux at future null infinity agrees with a frequency-domain reference to about
$10^{-12}$ in relative error. The flux also exhibits superconvergence under
spatial refinement, with measured orders exceeding the standard DG rate
$N+1$. For the eccentric orbit cases
considered here,
the orbit-averaged fluxes agree with independent frequency-domain
results to relative differences between $2.1\times10^{-13}$ and
$1.4\times10^{-11}$ including up to $(\ell,m)=(8,8)$.
These results demonstrate accurate, and stable gravitational-wave
and energy-flux computations can be performed with
a truncated outer and inner boundary 
for $s=\pm 2$ perturbations.
Together, these allow accurate horizon and far-field flux computations without evolving
through the near-horizon region where nonphysical growth can contaminate the solution.

A natural next step is to extend the DG solver to compute gravitational
perturbations on a Kerr black hole.
Previous work developed
a DG scheme for the scalar ($s=0$) Teukolsky equation on Kerr, including its
harmonic mode coupling~\cite{Vishal:2023fye}. 
Here we have shown the more
singular gravitational source on Schwarzschild can be handled
with methods similar to those used in Ref.~\cite{Vishal:2023fye},
paving the way for a more general purpose DG solver for generic orbits on Kerr.
Such an extension would require generalizing the radiation outer
boundary condition, horizon boundary treatment, and asymptotic waveform
and horizon-teleportation kernels developed here to Kerr spacetime.
Beyond this, our solver could be used to compute the dissipative
self-force along an inspiraling trajectory, enabling the generation of
zeroth post-adiabatic (0PA) waveforms; coupled with an inspiral model,
this would allow our fixed-orbit flux and waveform computations to be
extended to a full inspiral-merger waveform pipeline suitable for
LISA data analysis.

\section*{Acknowledgments}
We thank Stephen Lau for his help constructing the ROBC and AWE kernels used in our numerical experiments.
S.B thanks Zachary Nasipak for his assistance in understanding and running pybhbt code for benchmarking and validation.
S.B also thanks Mohit Sharma for his valuable inputs and suggestions.
This work used the Black Hole Perturbation Toolkit (BHPT)~\cite{BHPToolkit}
 and the pybhpt package~\cite{pybhpt}. The authors
acknowledge support of NSF Grant DMS-2309609 and the Office of
Naval Research/Defense University Research Instrumentation Program (ONR/DURIP)
Grant No.~N00014181255. Many of the simulations were performed on the Research
UMass-URI UNITY  supercomputer supported by the Massachusetts Green High Performance Computing Center (MGHPCC).
We also acknowledge the use of AI tools to polish parts of the draft, write scripts for plotting and experiment setup, 
and help debug code. The authors acknowledge Anthropic for providing access to Claude through the Claude Team plan for
scientists.

\appendix
\section{Preliminaries on eccentric orbits in Schwarzschild spacetime}
\label{App:EccentricOrbits}

Due to the spherical symmetry of the Schwarzschild spacetime, we can restrict the motion of a particle to the
equatorial plane $\theta = \pi/2$. Introducing the eccentricity $e$ and semi-latus rectum $p$ of the orbit, we can 
write the radial coordinate of the particle as a function of the relativistic anomaly $\chi(t)$ as
\begin{align} \label{eq:rp_chi}
r_p(\chi(t)) = \frac{pM}{1 + e\cos\chi(t)}.
\end{align}
We shall be interested in the case of bound orbits, which requires $0 < e < 1$ and $p > 6 + 2e$.

Using parametrization~\eqref{eq:rp_chi}, we obtain the particle trajectory $(r_p(t), \phi_p(t))$ by solving the following system
of ordinary differential equations (following Refs.~\cite{CutlerKennefickPoisson1994,Hopper:2010}):
\begin{align}
  \frac{d\phi}{dt} &= \frac{(p-2-2e\cos\chi)(1+e\cos\chi)^2}{M p^{3/2}\sqrt{(p-2)^2-4e^2}}, \\
  \frac{d\chi}{dt} &= \frac{(1+e\cos\chi)^2\sqrt{p-6-2e\cos\chi}(p-2-2e\cos\chi)}{M p^2 \sqrt{(p-2)^2-4e^2}}.
\end{align}
We use the relativistic anomaly $\chi(t)$ rather than $r_p(t)$ as a parameter to describe the motion of the particle, 
since the former increases monotonically through radial turning points.
The trajectory is thus obtained by integrating the above equations numerically, 
starting from periastron with $\chi(0)=\phi_p(0)=0$.
Hence $r_p(0)=pM/(1+e)$, and the fixed particle location $\xi_p=x_p(0)$ (Sec.~\ref{Sec:Coordtrans}) is the tortoise coordinate at periastron.
As noted in Sec.~\ref{RemoveFirstDirac}, the derivatives $x_p'$, $x_p''$, and $x_p'''$ are needed for the source terms and are obtained analytically from these equations, not from this numerical $\chi(t)$.
Finally, we note that the eccentricity $e$ and semi-latus rectum $p$ are related to the orbital energy $E$ and angular momentum $L$ of the particle by
\begin{align}
E^2 &= \frac{(p-2-2e)(p-2+2e)}{p(p-3-e^2)}, \\
L^2 &= \frac{p^2M^2}{p-3-e^2}.
\end{align}

The radial coordinate of the 
particle oscillates between the periastron $r_{\rm peri} = pM/(1+e)$ 
and the apastron $r_{\rm apo} = pM/(1-e)$. The radial period 
$T_r$ is given by
\begin{align}
T_r &= \int_0^{2\pi} \frac{dt}{d\chi} d\chi \nonumber\\
&= \int_0^{2\pi} \frac{p^2M\sqrt{(p-2)^2-4e^2}}{(1+e\cos\chi)^2 (p-2-2e\cos\chi)} \nonumber\\
&\quad\times \frac{d\chi}{\sqrt{p-6-2e\cos\chi}}.
\end{align}
When $e \neq 0$, we average the energy fluxes over three 
radial periods to obtain an orbit-averaged energy flux.

\section{Rules for Dirac delta distributions and their derivatives}
\label{sec:DiracRules}

Throughout this paper, we have used the following rules for Dirac delta distributions and their derivatives. Let $f(x)$ be a smooth function and $x_0$ be a constant. Then we have
\begin{align}
f(x)\delta(x-x_0) &= f(x_0)\delta(x-x_0), \nonumber \\
f(x)\delta^{(1)}(x-x_0) &= f(x_0)\delta^{(1)}(x-x_0) \nonumber \\
& - f'(x_0)\delta(x-x_0), \nonumber \\
f(x)\delta^{(2)}(x-x_0) &= f(x_0)\delta^{(2)}(x-x_0) \nonumber \\
& - 2f'(x_0)\delta^{(1)}(x-x_0) \nonumber\\
&\quad+ f''(x_0)\delta(x-x_0) \nonumber \,.
\end{align}

\section{Horizon ROBC and AWE construction for $s=+2$}
\label{App:HorizonKernels}

Radiation boundary kernels and asymptotic waveform evaluation (AWE)
are by now established tools for
numerical computation of black hole perturbations~\cite{lau2004rapid,Benedict:2012ve}.
Reference~\cite{Bishoyi:2026dwl} formulated, computed, and tested these
kernels for the right boundary of the Bardeen--Press equation~\eqref{eq:teuk0-1p1-v3}.
Here we describe the same construction for the left (horizon-side) boundary 
of the computational domain.

We express Eq.~\eqref{eq:teuk0-1p1-v3} 
in terms of dimensionless variables $\tau=t/(2M)$, $\rho=r/(2M)$, and
$\rho_*=x/(2M)=\rho+\log(\rho-1)$, with
$f=1-1/\rho$. In terms of the dimensionless 
variables, the left boundary $r_L$ is at $\rho_L=r_L/(2M)$.
Assume that the omitted region $1<\rho<\rho_L$ contains no sources
and that both the initial field and its time derivative vanish there.
The Laplace transform of Eq.~\eqref{eq:teuk0-1p1-v3} in this region
then gives Eq.~(2.7) of Ref.~\cite{Bishoyi:2026dwl}.
Reusing $\psi_{\ell m}$ for the field expressed in dimensionless coordinates,
we define
\begin{align}
\widehat\psi_{\ell m}(\sigma,\rho)=\int_0^\infty e^{-\sigma\tau}
\psi_{\ell m}(\tau, \rho)\,d\tau \,.
\end{align}
The resulting radial ODE is the starting point of our kernel derivation.

We factor the solution traveling toward the horizon (the ``down'' solution) as
\begin{equation}\label{eq:horizon_factor}
\widehat\psi_{\ell m}(\sigma,\rho)
=a_{\ell m}(\sigma)e^{\sigma\rho_*}\rho^{2s}H_\ell(\sigma,\rho).
\end{equation}
Substitution of Eq.~\eqref{eq:horizon_factor} into 
Eq.~(2.7) of Ref.~\cite{Bishoyi:2026dwl}
yields $H_\ell''+P_LH_\ell'+Q_\ell^LH_\ell=0$, where primes
denote $\rho$ derivatives. Defining $c_{\ell s}=\ell(\ell+1)+(s-1)^2$, we have
\begin{align}\label{eq:horizon_PQ}
P_L&=2\sigma+\frac{3s-1}{\rho}+\frac{2\sigma+1-s}{\rho-1},\\
Q_\ell^L&=\frac{(s-1)(2s-1)}{\rho^2}+c_{\ell s}
\left(\frac1\rho-\frac1{\rho-1}\right).\nonumber
\end{align}
The finite singular point at the horizon $\rho=1$ is regular,
so we look for Frobenius series solutions. 
The indicial equation is $\nu(\nu+2\sigma-s)=0$, and the 
down solution corresponds to $\nu=0$, giving
\begin{equation}\label{eq:horizon_frobenius}
H_\ell(\sigma,\rho)=\sum_{n=0}^{\infty}h_{\ell n}(\sigma)(\rho-1)^n,
\qquad h_{\ell 0}=1,
\end{equation}
with coefficients determined recursively. For $\ell=s=2$, the
horizon-normalized function $H_2$ has poles at $\sigma=0,1/2$.
We therefore use the regularized function $J_2=2\sigma(2\sigma-1)H_2$
to evaluate the kernel ratios at and near these frequencies.
In particular, $H_2'/H_2=J_2'/J_2$, and $1/H_2$ (needed later on)
is evaluated as $2\sigma(2\sigma-1)/J_2$.

\subsection{Radiation boundary kernel construction}

We are now in a position to construct the left radiation boundary kernel.
With these assumptions and the ingoing condition at the horizon, the
solution in the omitted region is proportional to the down solution.
Applying the Sommerfeld operator
$(-\sigma+\partial_{\rho_*})$ to the factorization~\eqref{eq:horizon_factor} gives
\begin{align}\label{eq:horizon_kernel1}
(-\sigma+\partial_{\rho_*})\widehat\psi_{\ell m} = \frac f\rho(2s-\widehat\omega_\ell^L)\widehat\psi_{\ell m}\,,
\end{align}
where the left radiation boundary kernel is 
\begin{align}\label{eq:horizon_kernel2}
\widehat\omega_\ell^L&=-\rho\frac{H_\ell'}{H_\ell} \,.
\end{align}
We define the left radiation kernel with the opposite sign to the
right kernel in Eq.~(2.17) of Ref.~\cite{Bishoyi:2026dwl}.

Let $\omega_\ell^L$ be the inverse Laplace transform of $\widehat\omega_\ell^L$, 
and define the physical time-domain kernel in terms of the dimensionless 
one: $\Omega_\ell^L(t)=\omega_\ell^L(t/(2M),\rho_L)/(2M)$.
The inverse Laplace transform of Eq.~\eqref{eq:horizon_kernel1} gives
the time-domain left radiation boundary condition as
\begin{align}\label{eq:horizon_robc_general}
W_{\ell m}^+(t,r_L)={}&\frac{2sf_L}{r_L}\psi_L^{\ell m}(t)\nonumber\\
&-\frac{f_L}{r_L}\int_0^t\Omega_\ell^L(t-t')\psi_L^{\ell m}(t')\,dt',
\end{align}
where $\psi_L^{\ell m}(t)=\psi_{\ell m}(t,r_L)$. 
In this expression, we have substituted the characteristic variable
$W_{\ell m}^+=-\partial_t\psi_{\ell m}+\partial_x\psi_{\ell m}$.

To examine the large-frequency behavior of the left kernel, we
follow the formal balance argument of Refs.~\cite{lau2004rapid,Bishoyi:2026dwl}.
First note that the left kernel solves a Riccati equation
\begin{equation}\label{eq:horizon_riccati}
(\widehat\omega_\ell^L)'=
\frac{(\widehat\omega_\ell^L)^2}{\rho}
+\left(\frac1\rho-P_L\right)\widehat\omega_\ell^L+\rho Q_\ell^L.
\end{equation}
Carrying out a balance argument analogous to the one
given in Ref.~\cite{Bishoyi:2026dwl}, we obtain
\begin{align}\label{eq:horizon_highfreq}
\widehat\omega_\ell^L
=&-\frac{\ell(\ell+1)-s(s-1)}{2\sigma\rho}
\nonumber\\
&-\frac{(s-1)(2s-1)}{2\sigma\rho^2}
+O(\sigma^{-2}).
\end{align}
At fixed $\rho>1$, this formal expansion suggests $O(\sigma^{-1})$
decay of $\widehat\omega_\ell^L$ along the inversion contour.

\subsection{Signal teleportation to the horizon}

We teleport data from $\rho_L$ directly to the horizon $\rho_H=1$,
taking the limit at fixed advanced time $v=t+x(r)$ as in
Eq.~\eqref{eq:horizon_waveform}. Define $C_H=\rho_L^{-2s}$ and
$\rho_{*,L}=x_L/(2M)$. Eliminating $a_{\ell m}(\sigma)$ between
the boundary field and the horizon limit of Eq.~\eqref{eq:horizon_factor} gives
\begin{multline}\label{eq:horizon_teleport}
\lim_{\rho\to1^+}\left[
e^{-\sigma(\rho_*-\rho_{*,L})}\widehat\psi_{\ell m}(\sigma,\rho)
\right]\\
=C_H\left[1+\widehat\varphi_\ell^H\right]
\widehat\psi_{\ell m}(\sigma,\rho_L),
\end{multline}
where we have used $H_\ell(\sigma,1)=1$ and define the kernel by
\begin{align}\label{eq:horizon_transfer}
\widehat\varphi_\ell^H =\frac{1}{H_\ell(\sigma,\rho_L)} -1.
\end{align}
This is the inward counterpart of Eqs.~(3.1)--(3.6) of
Ref.~\cite{Bishoyi:2026dwl}.
Finally, we note that at fixed $\rho_L>1$, the kernel
$\widehat\varphi_\ell^H$ decays as $O(\sigma^{-1})$ for large $\sigma$, 
which provides the motivation for the ``-1'' appearing in Eq.~\eqref{eq:horizon_transfer}.

Writing $\Phi_\ell^H(t)=\varphi_\ell^H(t/(2M))/(2M)$, inversion gives
\begin{multline}\label{eq:horizon_teleport_general}
\psi_H^{\ell m}(t+x_L)=C_H\bigg[\psi_L^{\ell m}(t)\\
+\int_0^t\Phi_\ell^H(t-t')\psi_L^{\ell m}(t')\,dt'\bigg] \,.
\end{multline}

\bibliography{References}

\begin{thebibliography}{47}%
\makeatletter
\providecommand \@ifxundefined [1]{%
 \@ifx{#1\undefined}
}%
\providecommand \@ifnum [1]{%
 \ifnum #1\expandafter \@firstoftwo
 \else \expandafter \@secondoftwo
 \fi
}%
\providecommand \@ifx [1]{%
 \ifx #1\expandafter \@firstoftwo
 \else \expandafter \@secondoftwo
 \fi
}%
\providecommand \natexlab [1]{#1}%
\providecommand \enquote  [1]{``#1''}%
\providecommand \bibnamefont  [1]{#1}%
\providecommand \bibfnamefont [1]{#1}%
\providecommand \citenamefont [1]{#1}%
\providecommand \href@noop [0]{\@secondoftwo}%
\providecommand \href [0]{\begingroup \@sanitize@url \@href}%
\providecommand \@href[1]{\@@startlink{#1}\@@href}%
\providecommand \@@href[1]{\endgroup#1\@@endlink}%
\providecommand \@sanitize@url [0]{\catcode `\\12\catcode `\$12\catcode
  `\&12\catcode `\#12\catcode `\^12\catcode `\_12\catcode `\%12\relax}%
\providecommand \@@startlink[1]{}%
\providecommand \@@endlink[0]{}%
\providecommand \url  [0]{\begingroup\@sanitize@url \@url }%
\providecommand \@url [1]{\endgroup\@href {#1}{\urlprefix }}%
\providecommand \urlprefix  [0]{URL }%
\providecommand \Eprint [0]{\href }%
\providecommand \doibase [0]{http://dx.doi.org/}%
\providecommand \selectlanguage [0]{\@gobble}%
\providecommand \bibinfo  [0]{\@secondoftwo}%
\providecommand \bibfield  [0]{\@secondoftwo}%
\providecommand \translation [1]{[#1]}%
\providecommand \BibitemOpen [0]{}%
\providecommand \bibitemStop [0]{}%
\providecommand \bibitemNoStop [0]{.\EOS\space}%
\providecommand \EOS [0]{\spacefactor3000\relax}%
\providecommand \BibitemShut  [1]{\csname bibitem#1\endcsname}%
\let\auto@bib@innerbib\@empty
\bibitem [{\citenamefont {Afshordi}\ \emph {et~al.}(2025)\citenamefont
  {Afshordi} \emph {et~al.}}]{LISAConsortiumWaveformWorkingGroup:2023arg}%
  \BibitemOpen
  \bibfield  {author} {\bibinfo {author} {\bibfnamefont {Niayesh}\ \bibnamefont
  {Afshordi}} \emph {et~al.} (\bibinfo {collaboration} {LISA Consortium
  Waveform Working Group}),\ }\bibfield  {title} {\enquote {\bibinfo {title}
  {{Waveform modelling for the Laser Interferometer Space Antenna}},}\ }\href
  {\doibase 10.1007/s41114-025-00056-1} {\bibfield  {journal} {\bibinfo
  {journal} {Living Rev. Rel.}\ }\textbf {\bibinfo {volume} {28}},\ \bibinfo
  {pages} {9} (\bibinfo {year} {2025})},\ \Eprint
  {http://arxiv.org/abs/2311.01300} {arXiv:2311.01300 [gr-qc]} \BibitemShut
  {NoStop}%
\bibitem [{\citenamefont {Amaro-Seoane}\ \emph {et~al.}(2007)\citenamefont
  {Amaro-Seoane}, \citenamefont {Gair}, \citenamefont {Freitag}, \citenamefont
  {Miller}, \citenamefont {Mandel}, \citenamefont {Cutler},\ and\ \citenamefont
  {Babak}}]{Amaro-Seoane_2007}%
  \BibitemOpen
  \bibfield  {author} {\bibinfo {author} {\bibfnamefont {Pau}\ \bibnamefont
  {Amaro-Seoane}}, \bibinfo {author} {\bibfnamefont {Jonathan~R}\ \bibnamefont
  {Gair}}, \bibinfo {author} {\bibfnamefont {Marc}\ \bibnamefont {Freitag}},
  \bibinfo {author} {\bibfnamefont {M~Coleman}\ \bibnamefont {Miller}},
  \bibinfo {author} {\bibfnamefont {Ilya}\ \bibnamefont {Mandel}}, \bibinfo
  {author} {\bibfnamefont {Curt~J}\ \bibnamefont {Cutler}}, \ and\ \bibinfo
  {author} {\bibfnamefont {Stanislav}\ \bibnamefont {Babak}},\ }\bibfield
  {title} {\enquote {\bibinfo {title} {Intermediate and extreme mass-ratio
  inspirals—astrophysics, science applications and detection using lisa},}\
  }\href {\doibase 10.1088/0264-9381/24/17/R01} {\bibfield  {journal} {\bibinfo
   {journal} {Classical and Quantum Gravity}\ }\textbf {\bibinfo {volume}
  {24}},\ \bibinfo {pages} {R113} (\bibinfo {year} {2007})}\BibitemShut
  {NoStop}%
\bibitem [{\citenamefont {Cutler}\ and\ \citenamefont
  {Flanagan}(1994)}]{CutlerFlanagan1994}%
  \BibitemOpen
  \bibfield  {author} {\bibinfo {author} {\bibfnamefont {Curt}\ \bibnamefont
  {Cutler}}\ and\ \bibinfo {author} {\bibfnamefont {Eanna~E.}\ \bibnamefont
  {Flanagan}},\ }\bibfield  {title} {\enquote {\bibinfo {title} {{Gravitational
  waves from merging compact binaries: How accurately can one extract the
  binary's parameters from the inspiral wave form?}}}\ }\href {\doibase
  10.1103/PhysRevD.49.2658} {\bibfield  {journal} {\bibinfo  {journal} {Phys.
  Rev. D}\ }\textbf {\bibinfo {volume} {49}},\ \bibinfo {pages} {2658--2697}
  (\bibinfo {year} {1994})},\ \Eprint {http://arxiv.org/abs/gr-qc/9402014}
  {arXiv:gr-qc/9402014 [gr-qc]} \BibitemShut {NoStop}%
\bibitem [{\citenamefont {Khalvati}\ \emph {et~al.}(2026)\citenamefont
  {Khalvati}, \citenamefont {Lynch}, \citenamefont {Burke}, \citenamefont
  {Speri}, \citenamefont {van~de Meent},\ and\ \citenamefont
  {Nasipak}}]{Khalvati:2025ric}%
  \BibitemOpen
  \bibfield  {author} {\bibinfo {author} {\bibfnamefont {Hassan}\ \bibnamefont
  {Khalvati}}, \bibinfo {author} {\bibfnamefont {Philip}\ \bibnamefont
  {Lynch}}, \bibinfo {author} {\bibfnamefont {Ollie}\ \bibnamefont {Burke}},
  \bibinfo {author} {\bibfnamefont {Lorenzo}\ \bibnamefont {Speri}}, \bibinfo
  {author} {\bibfnamefont {Maarten}\ \bibnamefont {van~de Meent}}, \ and\
  \bibinfo {author} {\bibfnamefont {Zachary}\ \bibnamefont {Nasipak}},\
  }\bibfield  {title} {\enquote {\bibinfo {title} {{Systematic errors in fast
  relativistic waveforms for Extreme Mass Ratio Inspirals}},}\ }\href {\doibase
  10.1103/4ly7-zn15} {\bibfield  {journal} {\bibinfo  {journal} {Phys. Rev. D}\
  }\textbf {\bibinfo {volume} {113}},\ \bibinfo {pages} {084042} (\bibinfo
  {year} {2026})},\ \Eprint {http://arxiv.org/abs/2509.08875} {arXiv:2509.08875
  [gr-qc]} \BibitemShut {NoStop}%
\bibitem [{\citenamefont {Burke}\ \emph {et~al.}(2023)\citenamefont {Burke},
  \citenamefont {Piovano}, \citenamefont {Warburton}, \citenamefont {Lynch},
  \citenamefont {Speri}, \citenamefont {Kavanagh}, \citenamefont {Wardell},
  \citenamefont {Pound}, \citenamefont {Durkan},\ and\ \citenamefont
  {Miller}}]{Burke:2023lno}%
  \BibitemOpen
  \bibfield  {author} {\bibinfo {author} {\bibfnamefont {Ollie}\ \bibnamefont
  {Burke}}, \bibinfo {author} {\bibfnamefont {Gabriel~Andres}\ \bibnamefont
  {Piovano}}, \bibinfo {author} {\bibfnamefont {Niels}\ \bibnamefont
  {Warburton}}, \bibinfo {author} {\bibfnamefont {Philip}\ \bibnamefont
  {Lynch}}, \bibinfo {author} {\bibfnamefont {Lorenzo}\ \bibnamefont {Speri}},
  \bibinfo {author} {\bibfnamefont {Chris}\ \bibnamefont {Kavanagh}}, \bibinfo
  {author} {\bibfnamefont {Barry}\ \bibnamefont {Wardell}}, \bibinfo {author}
  {\bibfnamefont {Adam}\ \bibnamefont {Pound}}, \bibinfo {author}
  {\bibfnamefont {Leanne}\ \bibnamefont {Durkan}}, \ and\ \bibinfo {author}
  {\bibfnamefont {Jeremy}\ \bibnamefont {Miller}},\ }\bibfield  {title}
  {\enquote {\bibinfo {title} {{Assessing the importance of first
  post-adiabatic terms for small-mass-ratio binaries}},}\ }\href@noop {} {\
  (\bibinfo {year} {2023})},\ \Eprint {http://arxiv.org/abs/2310.08927}
  {arXiv:2310.08927 [gr-qc]} \BibitemShut {NoStop}%
\bibitem [{\citenamefont {Nasipak}(2024)}]{Nasipak:2023kej}%
  \BibitemOpen
  \bibfield  {author} {\bibinfo {author} {\bibfnamefont {Zachary}\ \bibnamefont
  {Nasipak}},\ }\bibfield  {title} {\enquote {\bibinfo {title} {{BHPWAVE: An
  adiabatic gravitational waveform model for compact objects undergoing
  quasi-circular inspirals into rotating massive black holes}},}\ }\href
  {\doibase 10.1103/PhysRevD.109.044020} {\bibfield  {journal} {\bibinfo
  {journal} {Phys. Rev. D}\ }\textbf {\bibinfo {volume} {109}},\ \bibinfo
  {pages} {044020} (\bibinfo {year} {2024})},\ \Eprint
  {http://arxiv.org/abs/2310.19706} {arXiv:2310.19706 [gr-qc]} \BibitemShut
  {NoStop}%
\bibitem [{\citenamefont {{Teukolsky}}(1973)}]{Teukolsky:1973ApJ}%
  \BibitemOpen
  \bibfield  {author} {\bibinfo {author} {\bibfnamefont {Saul~A.}\ \bibnamefont
  {{Teukolsky}}},\ }\bibfield  {title} {\enquote {\bibinfo {title}
  {{Perturbations of a Rotating Black Hole. I. Fundamental Equations for
  Gravitational, Electromagnetic, and Neutrino-Field Perturbations}},}\ }\href
  {\doibase 10.1086/152444} {\bibfield  {journal} {\bibinfo  {journal}
  {Astrophysical Journal}\ }\textbf {\bibinfo {volume} {185}},\ \bibinfo
  {pages} {635--648} (\bibinfo {year} {1973})}\BibitemShut {NoStop}%
\bibitem [{\citenamefont {Fujita}\ and\ \citenamefont
  {Tagoshi}(2005)}]{fujita2005new}%
  \BibitemOpen
  \bibfield  {author} {\bibinfo {author} {\bibfnamefont {Ryuichi}\ \bibnamefont
  {Fujita}}\ and\ \bibinfo {author} {\bibfnamefont {Hideyuki}\ \bibnamefont
  {Tagoshi}},\ }\bibfield  {title} {\enquote {\bibinfo {title} {New numerical
  methods to evaluate homogeneous solutions of the {Teukolsky} equation. ii:
  —solutions of the continued fraction equation—},}\ }\href@noop {}
  {\bibfield  {journal} {\bibinfo  {journal} {Progress of theoretical physics}\
  }\textbf {\bibinfo {volume} {113}},\ \bibinfo {pages} {1165--1182} (\bibinfo
  {year} {2005})}\BibitemShut {NoStop}%
\bibitem [{\citenamefont {Barton}\ \emph {et~al.}(2008)\citenamefont {Barton},
  \citenamefont {Lazar}, \citenamefont {Kennefick}, \citenamefont {Khanna},\
  and\ \citenamefont {Burko}}]{Barton:2008fd}%
  \BibitemOpen
  \bibfield  {author} {\bibinfo {author} {\bibfnamefont {Jonathan~L.}\
  \bibnamefont {Barton}}, \bibinfo {author} {\bibfnamefont {David~J.}\
  \bibnamefont {Lazar}}, \bibinfo {author} {\bibfnamefont {Daniel~J.}\
  \bibnamefont {Kennefick}}, \bibinfo {author} {\bibfnamefont {Gaurav}\
  \bibnamefont {Khanna}}, \ and\ \bibinfo {author} {\bibfnamefont {Lior~M.}\
  \bibnamefont {Burko}},\ }\bibfield  {title} {\enquote {\bibinfo {title}
  {{Computational Efficiency of Frequency- and Time-Domain Calculations of
  Extreme Mass-Ratio Binaries: Equatorial Orbits}},}\ }\href {\doibase
  10.1103/PhysRevD.78.064042} {\bibfield  {journal} {\bibinfo  {journal} {Phys.
  Rev. D}\ }\textbf {\bibinfo {volume} {78}},\ \bibinfo {pages} {064042}
  (\bibinfo {year} {2008})},\ \Eprint {http://arxiv.org/abs/0804.1075}
  {arXiv:0804.1075 [gr-qc]} \BibitemShut {NoStop}%
\bibitem [{\citenamefont {Krivan}\ \emph {et~al.}(1996)\citenamefont {Krivan},
  \citenamefont {Laguna},\ and\ \citenamefont
  {Papadopoulos}}]{krivan1996dynamics}%
  \BibitemOpen
  \bibfield  {author} {\bibinfo {author} {\bibfnamefont {William}\ \bibnamefont
  {Krivan}}, \bibinfo {author} {\bibfnamefont {Pablo}\ \bibnamefont {Laguna}},
  \ and\ \bibinfo {author} {\bibfnamefont {Philippos}\ \bibnamefont
  {Papadopoulos}},\ }\bibfield  {title} {\enquote {\bibinfo {title} {Dynamics
  of scalar fields in the background of rotating black holes},}\ }\href@noop {}
  {\bibfield  {journal} {\bibinfo  {journal} {Physical Review D}\ }\textbf
  {\bibinfo {volume} {54}},\ \bibinfo {pages} {4728} (\bibinfo {year}
  {1996})}\BibitemShut {NoStop}%
\bibitem [{\citenamefont {Krivan}\ \emph {et~al.}(1997)\citenamefont {Krivan},
  \citenamefont {Laguna}, \citenamefont {Papadopoulos},\ and\ \citenamefont
  {Andersson}}]{krivan1997dynamics}%
  \BibitemOpen
  \bibfield  {author} {\bibinfo {author} {\bibfnamefont {William}\ \bibnamefont
  {Krivan}}, \bibinfo {author} {\bibfnamefont {Pablo}\ \bibnamefont {Laguna}},
  \bibinfo {author} {\bibfnamefont {Philippos}\ \bibnamefont {Papadopoulos}}, \
  and\ \bibinfo {author} {\bibfnamefont {Nils}\ \bibnamefont {Andersson}},\
  }\bibfield  {title} {\enquote {\bibinfo {title} {Dynamics of perturbations of
  rotating black holes},}\ }\href@noop {} {\bibfield  {journal} {\bibinfo
  {journal} {Physical Review D}\ }\textbf {\bibinfo {volume} {56}},\ \bibinfo
  {pages} {3395} (\bibinfo {year} {1997})}\BibitemShut {NoStop}%
\bibitem [{\citenamefont {Lopez-Aleman}\ \emph {et~al.}(2003)\citenamefont
  {Lopez-Aleman}, \citenamefont {Khanna},\ and\ \citenamefont
  {Pullin}}]{lopez2003perturbative}%
  \BibitemOpen
  \bibfield  {author} {\bibinfo {author} {\bibfnamefont {Ramon}\ \bibnamefont
  {Lopez-Aleman}}, \bibinfo {author} {\bibfnamefont {Gaurav}\ \bibnamefont
  {Khanna}}, \ and\ \bibinfo {author} {\bibfnamefont {Jorge}\ \bibnamefont
  {Pullin}},\ }\bibfield  {title} {\enquote {\bibinfo {title} {Perturbative
  evolution of particle orbits around {Kerr} black holes: time-domain
  calculation},}\ }\href@noop {} {\bibfield  {journal} {\bibinfo  {journal}
  {Classical and Quantum Gravity}\ }\textbf {\bibinfo {volume} {20}},\ \bibinfo
  {pages} {3259} (\bibinfo {year} {2003})}\BibitemShut {NoStop}%
\bibitem [{\citenamefont {Khanna}(2004)}]{khanna2004teukolsky}%
  \BibitemOpen
  \bibfield  {author} {\bibinfo {author} {\bibfnamefont {Gaurav}\ \bibnamefont
  {Khanna}},\ }\bibfield  {title} {\enquote {\bibinfo {title} {{Teukolsky}
  evolution of particle orbits around {Kerr} black holes in the time domain:
  Elliptic and inclined orbits},}\ }\href@noop {} {\bibfield  {journal}
  {\bibinfo  {journal} {Physical Review D}\ }\textbf {\bibinfo {volume} {69}},\
  \bibinfo {pages} {024016} (\bibinfo {year} {2004})}\BibitemShut {NoStop}%
\bibitem [{\citenamefont {Burko}\ and\ \citenamefont
  {Khanna}(2007)}]{burko2007accurate}%
  \BibitemOpen
  \bibfield  {author} {\bibinfo {author} {\bibfnamefont {Lior~M}\ \bibnamefont
  {Burko}}\ and\ \bibinfo {author} {\bibfnamefont {Gaurav}\ \bibnamefont
  {Khanna}},\ }\bibfield  {title} {\enquote {\bibinfo {title} {Accurate
  time-domain gravitational waveforms for extreme-mass-ratio binaries},}\
  }\href@noop {} {\bibfield  {journal} {\bibinfo  {journal} {Europhysics
  Letters}\ }\textbf {\bibinfo {volume} {78}},\ \bibinfo {pages} {60005}
  (\bibinfo {year} {2007})}\BibitemShut {NoStop}%
\bibitem [{\citenamefont {Sundararajan}\ \emph {et~al.}(2007)\citenamefont
  {Sundararajan}, \citenamefont {Khanna},\ and\ \citenamefont
  {Hughes}}]{sundararajan2007towards}%
  \BibitemOpen
  \bibfield  {author} {\bibinfo {author} {\bibfnamefont {Pranesh~A}\
  \bibnamefont {Sundararajan}}, \bibinfo {author} {\bibfnamefont {Gaurav}\
  \bibnamefont {Khanna}}, \ and\ \bibinfo {author} {\bibfnamefont {Scott~A}\
  \bibnamefont {Hughes}},\ }\bibfield  {title} {\enquote {\bibinfo {title}
  {Towards adiabatic waveforms for inspiral into {Kerr} black holes: A new
  model of the source for the time domain perturbation equation},}\ }\href@noop
  {} {\bibfield  {journal} {\bibinfo  {journal} {Physical Review D}\ }\textbf
  {\bibinfo {volume} {76}},\ \bibinfo {pages} {104005} (\bibinfo {year}
  {2007})}\BibitemShut {NoStop}%
\bibitem [{\citenamefont {Zengino{\u{g}}lu}\ and\ \citenamefont
  {Khanna}(2011)}]{zenginouglu2011null}%
  \BibitemOpen
  \bibfield  {author} {\bibinfo {author} {\bibfnamefont {An{\i}l}\ \bibnamefont
  {Zengino{\u{g}}lu}}\ and\ \bibinfo {author} {\bibfnamefont {Gaurav}\
  \bibnamefont {Khanna}},\ }\bibfield  {title} {\enquote {\bibinfo {title}
  {Null infinity waveforms from extreme-mass-ratio inspirals in {Kerr}
  spacetime},}\ }\href@noop {} {\bibfield  {journal} {\bibinfo  {journal}
  {Physical Review X}\ }\textbf {\bibinfo {volume} {1}},\ \bibinfo {pages}
  {021017} (\bibinfo {year} {2011})}\BibitemShut {NoStop}%
\bibitem [{\citenamefont {Sundararajan}\ \emph {et~al.}(2008)\citenamefont
  {Sundararajan}, \citenamefont {Khanna}, \citenamefont {Hughes},\ and\
  \citenamefont {Drasco}}]{sundararajan2008towards}%
  \BibitemOpen
  \bibfield  {author} {\bibinfo {author} {\bibfnamefont {Pranesh~A}\
  \bibnamefont {Sundararajan}}, \bibinfo {author} {\bibfnamefont {Gaurav}\
  \bibnamefont {Khanna}}, \bibinfo {author} {\bibfnamefont {Scott~A}\
  \bibnamefont {Hughes}}, \ and\ \bibinfo {author} {\bibfnamefont {Steve}\
  \bibnamefont {Drasco}},\ }\bibfield  {title} {\enquote {\bibinfo {title}
  {Towards adiabatic waveforms for inspiral into {Kerr} black holes. ii.
  dynamical sources and generic orbits},}\ }\href@noop {} {\bibfield  {journal}
  {\bibinfo  {journal} {Physical Review D}\ }\textbf {\bibinfo {volume} {78}},\
  \bibinfo {pages} {024022} (\bibinfo {year} {2008})}\BibitemShut {NoStop}%
\bibitem [{\citenamefont {Sundararajan}\ \emph {et~al.}(2010)\citenamefont
  {Sundararajan}, \citenamefont {Khanna},\ and\ \citenamefont
  {Hughes}}]{sundararajan2010binary}%
  \BibitemOpen
  \bibfield  {author} {\bibinfo {author} {\bibfnamefont {Pranesh~A}\
  \bibnamefont {Sundararajan}}, \bibinfo {author} {\bibfnamefont {Gaurav}\
  \bibnamefont {Khanna}}, \ and\ \bibinfo {author} {\bibfnamefont {Scott~A}\
  \bibnamefont {Hughes}},\ }\bibfield  {title} {\enquote {\bibinfo {title}
  {Binary black hole merger gravitational waves and recoil in the large mass
  ratio limit},}\ }\href@noop {} {\bibfield  {journal} {\bibinfo  {journal}
  {Physical Review D}\ }\textbf {\bibinfo {volume} {81}},\ \bibinfo {pages}
  {104009} (\bibinfo {year} {2010})}\BibitemShut {NoStop}%
\bibitem [{\citenamefont {Burko}\ and\ \citenamefont
  {Khanna}(2016)}]{burko2016gravitational}%
  \BibitemOpen
  \bibfield  {author} {\bibinfo {author} {\bibfnamefont {Lior~M}\ \bibnamefont
  {Burko}}\ and\ \bibinfo {author} {\bibfnamefont {Gaurav}\ \bibnamefont
  {Khanna}},\ }\bibfield  {title} {\enquote {\bibinfo {title} {Gravitational
  waves from a plunge into a nearly extremal {Kerr} black hole},}\ }\href@noop
  {} {\bibfield  {journal} {\bibinfo  {journal} {Physical Review D}\ }\textbf
  {\bibinfo {volume} {94}},\ \bibinfo {pages} {084049} (\bibinfo {year}
  {2016})}\BibitemShut {NoStop}%
\bibitem [{\citenamefont {Harms}\ \emph {et~al.}(2014)\citenamefont {Harms},
  \citenamefont {Bernuzzi}, \citenamefont {Nagar},\ and\ \citenamefont
  {Zengino{\u{g}}lu}}]{harms2014new}%
  \BibitemOpen
  \bibfield  {author} {\bibinfo {author} {\bibfnamefont {Enno}\ \bibnamefont
  {Harms}}, \bibinfo {author} {\bibfnamefont {Sebastiano}\ \bibnamefont
  {Bernuzzi}}, \bibinfo {author} {\bibfnamefont {Alessandro}\ \bibnamefont
  {Nagar}}, \ and\ \bibinfo {author} {\bibfnamefont {An{\i}l}\ \bibnamefont
  {Zengino{\u{g}}lu}},\ }\bibfield  {title} {\enquote {\bibinfo {title} {A new
  gravitational wave generation algorithm for particle perturbations of the
  {Kerr} spacetime},}\ }\href@noop {} {\bibfield  {journal} {\bibinfo
  {journal} {Classical and Quantum Gravity}\ }\textbf {\bibinfo {volume}
  {31}},\ \bibinfo {pages} {245004} (\bibinfo {year} {2014})}\BibitemShut
  {NoStop}%
\bibitem [{\citenamefont {Field}\ \emph {et~al.}(2023)\citenamefont {Field},
  \citenamefont {Gottlieb}, \citenamefont {Grant}, \citenamefont {Isherwood},\
  and\ \citenamefont {Khanna}}]{field2023gpu}%
  \BibitemOpen
  \bibfield  {author} {\bibinfo {author} {\bibfnamefont {Scott~E}\ \bibnamefont
  {Field}}, \bibinfo {author} {\bibfnamefont {Sigal}\ \bibnamefont {Gottlieb}},
  \bibinfo {author} {\bibfnamefont {Zachary~J}\ \bibnamefont {Grant}}, \bibinfo
  {author} {\bibfnamefont {Leah~F}\ \bibnamefont {Isherwood}}, \ and\ \bibinfo
  {author} {\bibfnamefont {Gaurav}\ \bibnamefont {Khanna}},\ }\bibfield
  {title} {\enquote {\bibinfo {title} {A gpu-accelerated mixed-precision weno
  method for extremal black hole and gravitational wave physics
  computations},}\ }\href@noop {} {\bibfield  {journal} {\bibinfo  {journal}
  {Communications on Applied Mathematics and Computation}\ }\textbf {\bibinfo
  {volume} {5}},\ \bibinfo {pages} {97--115} (\bibinfo {year}
  {2023})}\BibitemShut {NoStop}%
\bibitem [{\citenamefont {Sopuerta}\ and\ \citenamefont
  {Laguna}(2006)}]{sopuerta2006finite}%
  \BibitemOpen
  \bibfield  {author} {\bibinfo {author} {\bibfnamefont {Carlos~F}\
  \bibnamefont {Sopuerta}}\ and\ \bibinfo {author} {\bibfnamefont {Pablo}\
  \bibnamefont {Laguna}},\ }\bibfield  {title} {\enquote {\bibinfo {title}
  {Finite element computation of the gravitational radiation emitted by a
  pointlike object orbiting a nonrotating black hole},}\ }\href@noop {}
  {\bibfield  {journal} {\bibinfo  {journal} {Physical Review D}\ }\textbf
  {\bibinfo {volume} {73}},\ \bibinfo {pages} {044028} (\bibinfo {year}
  {2006})}\BibitemShut {NoStop}%
\bibitem [{\citenamefont {Engquist}\ \emph {et~al.}(2005)\citenamefont
  {Engquist}, \citenamefont {Tornberg},\ and\ \citenamefont
  {Tsai}}]{engquist2005discretization}%
  \BibitemOpen
  \bibfield  {author} {\bibinfo {author} {\bibfnamefont {Bj{"o}rn}\
  \bibnamefont {Engquist}}, \bibinfo {author} {\bibfnamefont {Anna-Karin}\
  \bibnamefont {Tornberg}}, \ and\ \bibinfo {author} {\bibfnamefont {Richard}\
  \bibnamefont {Tsai}},\ }\bibfield  {title} {\enquote {\bibinfo {title}
  {Discretization of {Dirac} delta functions in level set methods},}\
  }\href@noop {} {\bibfield  {journal} {\bibinfo  {journal} {Journal of
  Computational Physics}\ }\textbf {\bibinfo {volume} {207}},\ \bibinfo {pages}
  {28--51} (\bibinfo {year} {2005})}\BibitemShut {NoStop}%
\bibitem [{\citenamefont {Tornberg}\ and\ \citenamefont
  {Engquist}(2004)}]{tornberg2004numerical}%
  \BibitemOpen
  \bibfield  {author} {\bibinfo {author} {\bibfnamefont {Anna-Karin}\
  \bibnamefont {Tornberg}}\ and\ \bibinfo {author} {\bibfnamefont {Bj{"o}rn}\
  \bibnamefont {Engquist}},\ }\bibfield  {title} {\enquote {\bibinfo {title}
  {Numerical approximations of singular source terms in differential
  equations},}\ }\href@noop {} {\bibfield  {journal} {\bibinfo  {journal}
  {Journal of Computational Physics}\ }\textbf {\bibinfo {volume} {200}},\
  \bibinfo {pages} {462--488} (\bibinfo {year} {2004})}\BibitemShut {NoStop}%
\bibitem [{\citenamefont {Vishal}\ \emph {et~al.}(2024)\citenamefont {Vishal},
  \citenamefont {Field}, \citenamefont {Rink}, \citenamefont {Gottlieb},\ and\
  \citenamefont {Khanna}}]{Vishal:2023fye}%
  \BibitemOpen
  \bibfield  {author} {\bibinfo {author} {\bibfnamefont {Manas}\ \bibnamefont
  {Vishal}}, \bibinfo {author} {\bibfnamefont {Scott~E.}\ \bibnamefont
  {Field}}, \bibinfo {author} {\bibfnamefont {Katie}\ \bibnamefont {Rink}},
  \bibinfo {author} {\bibfnamefont {Sigal}\ \bibnamefont {Gottlieb}}, \ and\
  \bibinfo {author} {\bibfnamefont {Gaurav}\ \bibnamefont {Khanna}},\
  }\bibfield  {title} {\enquote {\bibinfo {title} {{Toward
  exponentially-convergent simulations of extreme-mass-ratio inspirals: A
  time-domain solver for the scalar Teukolsky equation with singular source
  terms}},}\ }\href {\doibase 10.1103/PhysRevD.110.104009} {\bibfield
  {journal} {\bibinfo  {journal} {Phys. Rev. D}\ }\textbf {\bibinfo {volume}
  {110}},\ \bibinfo {pages} {104009} (\bibinfo {year} {2024})},\ \Eprint
  {http://arxiv.org/abs/2307.01349} {arXiv:2307.01349 [gr-qc]} \BibitemShut
  {NoStop}%
\bibitem [{\citenamefont {Canizares}\ \emph {et~al.}(2010)\citenamefont
  {Canizares}, \citenamefont {Sopuerta},\ and\ \citenamefont
  {Jaramillo}}]{canizares2010pseudospectral}%
  \BibitemOpen
  \bibfield  {author} {\bibinfo {author} {\bibfnamefont {Priscilla}\
  \bibnamefont {Canizares}}, \bibinfo {author} {\bibfnamefont {Carlos~F}\
  \bibnamefont {Sopuerta}}, \ and\ \bibinfo {author} {\bibfnamefont
  {Jos{\'e}~Luis}\ \bibnamefont {Jaramillo}},\ }\bibfield  {title} {\enquote
  {\bibinfo {title} {Pseudospectral collocation methods for the computation of
  the self-force on a charged particle: Generic orbits around a {Schwarzschild}
  black hole},}\ }\href@noop {} {\bibfield  {journal} {\bibinfo  {journal}
  {Physical Review D}\ }\textbf {\bibinfo {volume} {82}},\ \bibinfo {pages}
  {044023} (\bibinfo {year} {2010})}\BibitemShut {NoStop}%
\bibitem [{\citenamefont {Field}\ \emph {et~al.}(2009)\citenamefont {Field},
  \citenamefont {Hesthaven},\ and\ \citenamefont
  {Lau}}]{field2009discontinuous}%
  \BibitemOpen
  \bibfield  {author} {\bibinfo {author} {\bibfnamefont {Scott~E}\ \bibnamefont
  {Field}}, \bibinfo {author} {\bibfnamefont {Jan~S}\ \bibnamefont
  {Hesthaven}}, \ and\ \bibinfo {author} {\bibfnamefont {Stephen~R}\
  \bibnamefont {Lau}},\ }\bibfield  {title} {\enquote {\bibinfo {title}
  {Discontinuous {Galerkin} method for computing gravitational waveforms from
  extreme mass ratio binaries},}\ }\href@noop {} {\bibfield  {journal}
  {\bibinfo  {journal} {Classical and Quantum Gravity}\ }\textbf {\bibinfo
  {volume} {26}},\ \bibinfo {pages} {165010} (\bibinfo {year}
  {2009})}\BibitemShut {NoStop}%
\bibitem [{\citenamefont {Field}\ \emph {et~al.}(2022)\citenamefont {Field},
  \citenamefont {Gottlieb}, \citenamefont {Khanna},\ and\ \citenamefont
  {McClain}}]{field2022discontinuous}%
  \BibitemOpen
  \bibfield  {author} {\bibinfo {author} {\bibfnamefont {Scott~E}\ \bibnamefont
  {Field}}, \bibinfo {author} {\bibfnamefont {Sigal}\ \bibnamefont {Gottlieb}},
  \bibinfo {author} {\bibfnamefont {Gaurav}\ \bibnamefont {Khanna}}, \ and\
  \bibinfo {author} {\bibfnamefont {Ed}~\bibnamefont {McClain}},\ }\bibfield
  {title} {\enquote {\bibinfo {title} {Discontinuous {Galerkin} method for
  linear wave equations involving derivatives of the {Dirac} delta
  distribution},}\ }in\ \href {\doibase 10.1007/978-3-031-20432-6_19} {\emph
  {\bibinfo {booktitle} {Spectral and High Order Methods for Partial
  Differential Equations ICOSAHOM 2020+1}}},\ \bibinfo {series} {Lecture Notes
  in Computational Science and Engineering}, Vol.\ \bibinfo {volume} {137}\
  (\bibinfo  {publisher} {Springer International Publishing},\ \bibinfo {year}
  {2022})\ pp.\ \bibinfo {pages} {307--321},\ \Eprint
  {http://arxiv.org/abs/2211.14390} {arXiv:2211.14390 [math.NA]} \BibitemShut
  {NoStop}%
\bibitem [{\citenamefont {Vishal}\ \emph {et~al.}(2025)\citenamefont {Vishal},
  \citenamefont {Field}, \citenamefont {Gottlieb},\ and\ \citenamefont
  {Ryan}}]{Vishal:2025}%
  \BibitemOpen
  \bibfield  {author} {\bibinfo {author} {\bibfnamefont {Manas}\ \bibnamefont
  {Vishal}}, \bibinfo {author} {\bibfnamefont {Scott~E.}\ \bibnamefont
  {Field}}, \bibinfo {author} {\bibfnamefont {Sigal}\ \bibnamefont {Gottlieb}},
  \ and\ \bibinfo {author} {\bibfnamefont {Jennifer}\ \bibnamefont {Ryan}},\
  }\bibfield  {title} {\enquote {\bibinfo {title} {{Superconvergent
  Discontinuous Galerkin Method for the Scalar Teukolsky Equation on
  Hyperboloidal Domains: Efficient Waveform and Self-Force Computation}},}\
  }\href {\doibase 10.1007/s10714-025-03435-9} {\bibfield  {journal} {\bibinfo
  {journal} {Gen. Rel. Grav.}\ }\textbf {\bibinfo {volume} {57}} (\bibinfo
  {year} {2025}),\ 10.1007/s10714-025-03435-9},\ \Eprint
  {http://arxiv.org/abs/2503.11523} {arXiv:2503.11523 [gr-qc]} \BibitemShut
  {NoStop}%
\bibitem [{\citenamefont {Bishoyi}\ \emph {et~al.}(2026)\citenamefont
  {Bishoyi}, \citenamefont {Field},\ and\ \citenamefont
  {Lau}}]{Bishoyi:2026dwl}%
  \BibitemOpen
  \bibfield  {author} {\bibinfo {author} {\bibfnamefont {Som~Dev}\ \bibnamefont
  {Bishoyi}}, \bibinfo {author} {\bibfnamefont {Scott~E.}\ \bibnamefont
  {Field}}, \ and\ \bibinfo {author} {\bibfnamefont {Stephen~R.}\ \bibnamefont
  {Lau}},\ }\bibfield  {title} {\enquote {\bibinfo {title} {{Radiation outer
  boundary conditions and near-to-far field signal transformations for the
  Bardeen-Press equation}},}\ }\href@noop {} {\  (\bibinfo {year} {2026})},\
  \Eprint {http://arxiv.org/abs/2604.22734} {arXiv:2604.22734 [gr-qc]}
  \BibitemShut {NoStop}%
\bibitem [{\citenamefont {Vaswani}\ \emph {et~al.}(2026)\citenamefont
  {Vaswani}, \citenamefont {Barack}, \citenamefont {Long},\ and\ \citenamefont
  {Panosso~Macedo}}]{Vaswani:2026}%
  \BibitemOpen
  \bibfield  {author} {\bibinfo {author} {\bibfnamefont {Aditya}\ \bibnamefont
  {Vaswani}}, \bibinfo {author} {\bibfnamefont {Leor}\ \bibnamefont {Barack}},
  \bibinfo {author} {\bibfnamefont {Oliver}\ \bibnamefont {Long}}, \ and\
  \bibinfo {author} {\bibfnamefont {Rodrigo}\ \bibnamefont {Panosso~Macedo}},\
  }\bibfield  {title} {\enquote {\bibinfo {title} {{Time-domain framework for
  the Teukolsky equation with a particle source using comoving hyperboloidal
  coordinates}},}\ }\href@noop {} {\  (\bibinfo {year} {2026})},\ \Eprint
  {http://arxiv.org/abs/2606.26339} {arXiv:2606.26339 [gr-qc]} \BibitemShut
  {NoStop}%
\bibitem [{\citenamefont {Long}\ and\ \citenamefont
  {Barack}(2021)}]{Long:2021ufh}%
  \BibitemOpen
  \bibfield  {author} {\bibinfo {author} {\bibfnamefont {Oliver}\ \bibnamefont
  {Long}}\ and\ \bibinfo {author} {\bibfnamefont {Leor}\ \bibnamefont
  {Barack}},\ }\bibfield  {title} {\enquote {\bibinfo {title} {{Time-domain
  metric reconstruction for hyperbolic scattering}},}\ }\href {\doibase
  10.1103/PhysRevD.104.024014} {\bibfield  {journal} {\bibinfo  {journal}
  {Phys. Rev. D}\ }\textbf {\bibinfo {volume} {104}},\ \bibinfo {pages}
  {024014} (\bibinfo {year} {2021})},\ \Eprint
  {http://arxiv.org/abs/2105.05630} {arXiv:2105.05630 [gr-qc]} \BibitemShut
  {NoStop}%
\bibitem [{\citenamefont {Burko}\ \emph {et~al.}(2016)\citenamefont {Burko},
  \citenamefont {Khanna},\ and\ \citenamefont
  {Zengino{\u{g}}lu}}]{Burko:2016uvr}%
  \BibitemOpen
  \bibfield  {author} {\bibinfo {author} {\bibfnamefont {Lior~M.}\ \bibnamefont
  {Burko}}, \bibinfo {author} {\bibfnamefont {Gaurav}\ \bibnamefont {Khanna}},
  \ and\ \bibinfo {author} {\bibfnamefont {An{\i}l}\ \bibnamefont
  {Zengino{\u{g}}lu}},\ }\bibfield  {title} {\enquote {\bibinfo {title}
  {{Cauchy-horizon singularity inside perturbed Kerr black holes}},}\ }\href
  {\doibase 10.1103/PhysRevD.93.041501} {\bibfield  {journal} {\bibinfo
  {journal} {Phys. Rev. D}\ }\textbf {\bibinfo {volume} {93}},\ \bibinfo
  {pages} {041501} (\bibinfo {year} {2016})},\ \bibinfo {note} {[Erratum:
  Phys.Rev.D 96, 129903 (2017)]},\ \Eprint {http://arxiv.org/abs/1601.05120}
  {arXiv:1601.05120 [gr-qc]} \BibitemShut {NoStop}%
\bibitem [{\citenamefont {Bardeen}\ and\ \citenamefont
  {Press}(1973)}]{Bardeen:1973xb}%
  \BibitemOpen
  \bibfield  {author} {\bibinfo {author} {\bibfnamefont {J.~M.}\ \bibnamefont
  {Bardeen}}\ and\ \bibinfo {author} {\bibfnamefont {W.~H.}\ \bibnamefont
  {Press}},\ }\bibfield  {title} {\enquote {\bibinfo {title} {{Radiation fields
  in the schwarzschild background}},}\ }\href {\doibase 10.1063/1.1666175}
  {\bibfield  {journal} {\bibinfo  {journal} {J. Math. Phys.}\ }\textbf
  {\bibinfo {volume} {14}},\ \bibinfo {pages} {7--19} (\bibinfo {year}
  {1973})}\BibitemShut {NoStop}%
\bibitem [{\citenamefont {Stein}(2012)}]{SteinThesis}%
  \BibitemOpen
  \bibfield  {author} {\bibinfo {author} {\bibfnamefont {Leo}\ \bibnamefont
  {Stein}},\ }\emph {\bibinfo {title} {Probes of strong-field gravity}},\ \href
  {https://dspace.mit.edu/handle/1721.1/77256} {Ph.D. thesis},\ \bibinfo
  {school} {Massachusetts Institute of Technology} (\bibinfo {year}
  {2012})\BibitemShut {NoStop}%
\bibitem [{\citenamefont {Dolan}(2013)}]{dolan2013superradiant}%
  \BibitemOpen
  \bibfield  {author} {\bibinfo {author} {\bibfnamefont {Sam~R}\ \bibnamefont
  {Dolan}},\ }\bibfield  {title} {\enquote {\bibinfo {title} {Superradiant
  instabilities of rotating black holes in the time domain},}\ }\href@noop {}
  {\bibfield  {journal} {\bibinfo  {journal} {Physical Review D}\ }\textbf
  {\bibinfo {volume} {87}},\ \bibinfo {pages} {124026} (\bibinfo {year}
  {2013})}\BibitemShut {NoStop}%
\bibitem [{\citenamefont {Barack}\ and\ \citenamefont
  {Giudice}(2017)}]{barack2017time}%
  \BibitemOpen
  \bibfield  {author} {\bibinfo {author} {\bibfnamefont {Leor}\ \bibnamefont
  {Barack}}\ and\ \bibinfo {author} {\bibfnamefont {Paco}\ \bibnamefont
  {Giudice}},\ }\bibfield  {title} {\enquote {\bibinfo {title} {Time-domain
  metric reconstruction for self-force applications},}\ }\href@noop {}
  {\bibfield  {journal} {\bibinfo  {journal} {Physical Review D}\ }\textbf
  {\bibinfo {volume} {95}},\ \bibinfo {pages} {104033} (\bibinfo {year}
  {2017})}\BibitemShut {NoStop}%
\bibitem [{\citenamefont {Thorne}(1980)}]{Thorne:1980ru}%
  \BibitemOpen
  \bibfield  {author} {\bibinfo {author} {\bibfnamefont {K.~S.}\ \bibnamefont
  {Thorne}},\ }\bibfield  {title} {\enquote {\bibinfo {title} {{Multipole
  Expansions of Gravitational Radiation}},}\ }\href {\doibase
  10.1103/RevModPhys.52.299} {\bibfield  {journal} {\bibinfo  {journal} {Rev.
  Mod. Phys.}\ }\textbf {\bibinfo {volume} {52}},\ \bibinfo {pages} {299--339}
  (\bibinfo {year} {1980})}\BibitemShut {NoStop}%
\bibitem [{\citenamefont {Field}\ \emph {et~al.}(2010)\citenamefont {Field},
  \citenamefont {Hesthaven},\ and\ \citenamefont {Lau}}]{Field:2010xn}%
  \BibitemOpen
  \bibfield  {author} {\bibinfo {author} {\bibfnamefont {Scott~E.}\
  \bibnamefont {Field}}, \bibinfo {author} {\bibfnamefont {Jan~S.}\
  \bibnamefont {Hesthaven}}, \ and\ \bibinfo {author} {\bibfnamefont
  {Stephen~R.}\ \bibnamefont {Lau}},\ }\bibfield  {title} {\enquote {\bibinfo
  {title} {Persistent junk solutions in time-domain modeling of extreme mass
  ratio binaries},}\ }\href {\doibase 10.1103/PhysRevD.81.124030} {\bibfield
  {journal} {\bibinfo  {journal} {Phys. Rev. D}\ }\textbf {\bibinfo {volume}
  {81}},\ \bibinfo {pages} {124030} (\bibinfo {year} {2010})},\ \Eprint
  {http://arxiv.org/abs/1001.2578} {arXiv:1001.2578 [gr-qc]} \BibitemShut
  {NoStop}%
\bibitem [{\citenamefont {Jaramillo}\ \emph {et~al.}(2011)\citenamefont
  {Jaramillo}, \citenamefont {Sopuerta},\ and\ \citenamefont
  {Canizares}}]{Jaramillo:2011gu}%
  \BibitemOpen
  \bibfield  {author} {\bibinfo {author} {\bibfnamefont {Jose~Luis}\
  \bibnamefont {Jaramillo}}, \bibinfo {author} {\bibfnamefont {Carlos~F.}\
  \bibnamefont {Sopuerta}}, \ and\ \bibinfo {author} {\bibfnamefont
  {Priscilla}\ \bibnamefont {Canizares}},\ }\bibfield  {title} {\enquote
  {\bibinfo {title} {Are time-domain self-force calculations contaminated by
  jost solutions?}}\ }\href {\doibase 10.1103/PhysRevD.83.061503} {\bibfield
  {journal} {\bibinfo  {journal} {Phys. Rev. D}\ }\textbf {\bibinfo {volume}
  {83}},\ \bibinfo {pages} {061503} (\bibinfo {year} {2011})},\ \Eprint
  {http://arxiv.org/abs/1101.2324} {arXiv:1101.2324 [gr-qc]} \BibitemShut
  {NoStop}%
\bibitem [{\citenamefont {Poisson}(2004)}]{Poisson:2004cw}%
  \BibitemOpen
  \bibfield  {author} {\bibinfo {author} {\bibfnamefont {Eric}\ \bibnamefont
  {Poisson}},\ }\bibfield  {title} {\enquote {\bibinfo {title} {Absorption of
  mass and angular momentum by a black hole: Time-domain formalisms for
  gravitational perturbations, and the small-hole or slow-motion
  approximation},}\ }\href {\doibase 10.1103/PhysRevD.70.084044} {\bibfield
  {journal} {\bibinfo  {journal} {Phys. Rev. D}\ }\textbf {\bibinfo {volume}
  {70}},\ \bibinfo {pages} {084044} (\bibinfo {year} {2004})},\ \Eprint
  {http://arxiv.org/abs/gr-qc/0407050} {arXiv:gr-qc/0407050} \BibitemShut
  {NoStop}%
\bibitem [{\citenamefont {Benedict}\ \emph {et~al.}(2013)\citenamefont
  {Benedict}, \citenamefont {Field},\ and\ \citenamefont
  {Lau}}]{Benedict:2012ve}%
  \BibitemOpen
  \bibfield  {author} {\bibinfo {author} {\bibfnamefont {Alex~G.}\ \bibnamefont
  {Benedict}}, \bibinfo {author} {\bibfnamefont {Scott~E.}\ \bibnamefont
  {Field}}, \ and\ \bibinfo {author} {\bibfnamefont {Stephen~R.}\ \bibnamefont
  {Lau}},\ }\bibfield  {title} {\enquote {\bibinfo {title} {{Fast evaluation of
  asymptotic waveforms from gravitational perturbations}},}\ }\href {\doibase
  10.1088/0264-9381/30/5/055015} {\bibfield  {journal} {\bibinfo  {journal}
  {Class. Quant. Grav.}\ }\textbf {\bibinfo {volume} {30}},\ \bibinfo {pages}
  {055015} (\bibinfo {year} {2013})},\ \Eprint {http://arxiv.org/abs/1210.1565}
  {arXiv:1210.1565 [gr-qc]} \BibitemShut {NoStop}%
\bibitem [{\citenamefont {Hopper}\ and\ \citenamefont
  {Evans}(2010)}]{Hopper:2010}%
  \BibitemOpen
  \bibfield  {author} {\bibinfo {author} {\bibfnamefont {Seth}\ \bibnamefont
  {Hopper}}\ and\ \bibinfo {author} {\bibfnamefont {Charles~R.}\ \bibnamefont
  {Evans}},\ }\bibfield  {title} {\enquote {\bibinfo {title} {{Gravitational
  perturbations and metric reconstruction: Method of extended homogeneous
  solutions applied to eccentric orbits on a Schwarzschild black hole}},}\
  }\href {\doibase 10.1103/PhysRevD.82.084010} {\bibfield  {journal} {\bibinfo
  {journal} {Phys. Rev. D}\ }\textbf {\bibinfo {volume} {82}},\ \bibinfo
  {pages} {084010} (\bibinfo {year} {2010})},\ \Eprint
  {http://arxiv.org/abs/1006.4907} {arXiv:1006.4907 [gr-qc]} \BibitemShut
  {NoStop}%
\bibitem [{BHP()}]{BHPToolkit}%
  \BibitemOpen
  \href@noop {} {\enquote {\bibinfo {title} {{Black Hole Perturbation
  Toolkit}},}\ }\bibinfo {howpublished}
  {(\href{http://bhptoolkit.org/}{bhptoolkit.org})}\BibitemShut {NoStop}%
\bibitem [{\citenamefont {Nasipak}()}]{pybhpt}%
  \BibitemOpen
  \bibfield  {author} {\bibinfo {author} {\bibfnamefont {Zachary}\ \bibnamefont
  {Nasipak}},\ }\href@noop {} {\enquote {\bibinfo {title} {{pybhpt: Black Hole
  Perturbation Theory and Self-Force Algorithms in Python}},}\ }\bibinfo
  {howpublished}
  {(\href{https://github.com/znasipak/pybhpt}{github.com/znasipak/pybhpt})}\BibitemShut
  {NoStop}%
\bibitem [{\citenamefont {Cutler}\ \emph {et~al.}(1994)\citenamefont {Cutler},
  \citenamefont {Kennefick},\ and\ \citenamefont
  {Poisson}}]{CutlerKennefickPoisson1994}%
  \BibitemOpen
  \bibfield  {author} {\bibinfo {author} {\bibfnamefont {Curt}\ \bibnamefont
  {Cutler}}, \bibinfo {author} {\bibfnamefont {Daniel}\ \bibnamefont
  {Kennefick}}, \ and\ \bibinfo {author} {\bibfnamefont {Eric}\ \bibnamefont
  {Poisson}},\ }\bibfield  {title} {\enquote {\bibinfo {title} {{Gravitational
  radiation reaction for bound motion around a Schwarzschild black hole}},}\
  }\href {\doibase 10.1103/PhysRevD.50.3816} {\bibfield  {journal} {\bibinfo
  {journal} {Phys. Rev. D}\ }\textbf {\bibinfo {volume} {50}},\ \bibinfo
  {pages} {3816--3835} (\bibinfo {year} {1994})}\BibitemShut {NoStop}%
\bibitem [{\citenamefont {Lau}(2004)}]{lau2004rapid}%
  \BibitemOpen
  \bibfield  {author} {\bibinfo {author} {\bibfnamefont {Stephen~R}\
  \bibnamefont {Lau}},\ }\bibfield  {title} {\enquote {\bibinfo {title} {Rapid
  evaluation of radiation boundary kernels for time-domain wave propagation on
  blackholes: theory and numerical methods},}\ }\href@noop {} {\bibfield
  {journal} {\bibinfo  {journal} {Journal of Computational Physics}\ }\textbf
  {\bibinfo {volume} {199}},\ \bibinfo {pages} {376--422} (\bibinfo {year}
  {2004})}\BibitemShut {NoStop}%
\end{thebibliography}%

\end{document}